\documentclass[fleqn,usenatbib]{mnras}

\usepackage{amsmath}	% Advanced maths commands
\usepackage{txfonts}

\usepackage[T1]{fontenc}

\DeclareRobustCommand{\VAN}[3]{#2}
\let\VANthebibliography\thebibliography
\def\thebibliography{\DeclareRobustCommand{\VAN}[3]{##3}\VANthebibliography}

\usepackage{graphicx}	% Including figure files
\usepackage{pdflscape}
\usepackage{natbib}
\usepackage{float}
\usepackage{listings}
\usepackage{newfloat}
\usepackage{booktabs}
\usepackage{threeparttable}
\usepackage{makecell}
\usepackage{multirow}
\newcommand{\AzvCcmChiFixed}{19.7}  % C12 (a) AzV 456 CCM89: reduced chi2 of the UV at R_G24 (no free parameter)
\newcommand{\AzvLmctwoChiFixed}{8.3}  % C12 (a) AzV 456 LMC2: reduced chi2 of the UV at R_G24 (no free parameter)
\newcommand{\AzvLmctwoChiKuv}{7.8}  % C12 AzV 456 LMC2: reduced chi2 (dof N - 1), k-space, uv
\newcommand{\AzvLmctwoDevKuvPct}{+20}  % C12 AzV 456 LMC2: (R_fit/R_G24 - 1), uv (%)
\newcommand{\AzvLmctwoRvKuv}{2.871}  % C12 AzV 456 LMC2: best-fit R(V), k-space, uv
\newcommand{\AzvLmctwoRvKuvErrSc}{0.067}  % its error scaled by sqrt(chi2_red) (uv)
\newcommand{\AzvRvGtwofour}{2.39}  % AzV 456 G24 R(V)
\newcommand{\AzvRvGtwofourErr}{0.10}  % its error
\newcommand{\AzvtwoonefourChi}{81.6}  % azv214 reduced chi2 at R_phot
\newcommand{\AzvtwoonefourRvErr}{0.25}  % its uncertainty
\newcommand{\AzvtwoonefourRvFit}{3.97}  % azv214 best-fit R(V)
\newcommand{\AzvtwoonefourRvPub}{2.59}  % AzV 214 photometric R(V)
\newcommand{\ChiTolPct}{5}  % step-2 chi2 tolerance above chi2_min (%)
\newcommand{\ContTabMaxTex}{$2 \times 10^{-5}$}  % continuity at x = 3.3, tabulated coefficients (LaTeX form)
\newcommand{\DeMaxiter}{1000}  % DE maxiter
\newcommand{\GzeroErrShiftMatch}{24}  % G03 LMC/LMC2 errors = SMC Bar shifted by 2 (rows)
\newcommand{\GzeroErrShiftRows}{25}  % rows compared for the shift
\newcommand{\InjDRHi}{10.0}  % C13: 84th percentile of Delta_R over the sets (A/AV, %)
\newcommand{\InjDRKHi}{46.4}  % C13: 84th percentile of Delta_R over the sets (k, %)
\newcommand{\InjDRKLo}{22.0}  % C13: 16th percentile of Delta_R over the sets (k, %)
\newcommand{\InjDRKMed}{32.9}  % C13: median Delta_R over the sets (k, %)
\newcommand{\InjDRLo}{4.6}  % C13: 16th percentile of Delta_R over the sets (A/AV, %)
\newcommand{\InjDRMed}{6.9}  % C13: median Delta_R over the sets (A/AV, %)
\newcommand{\InjNLeReal}{7}  % C13: number of sets with Delta_R (A/AV) <= the real SMC value
\newcommand{\InjNSets}{100}  % C13: synthetic zero-information SMC sets
\newcommand{\LmcBootNNc}{15}  % LMC bootstrap replicates not converged
\newcommand{\LmcCcmOptnirChi}{1.62}  % LMC: CCM optical-NIR reduced chi2 to the average (x <= 3.3, C2 points out, dof N-1)
\newcommand{\LmcCcmOptnirChiPrinted}{8.0}  % LMC: same with the C2 point as printed
\newcommand{\LmcCcmStat}{0.39}  % LMC CCM MW median rms at R_phot
\newcommand{\LmcChiAvgFullTwosf}{0.68}  % LMC chi2 to the average, full curve (C2 points out) 2 sig figs
\newcommand{\LmcChiAvgPrinted}{2.05}  % LMC full chi2 with C2 point as printed
\newcommand{\LmcChiAvgUvTwosf}{0.51}  % LMC chi2 to the average, UV (dof N-1) 2 sig figs
\newcommand{\LmcCurveSeedPct}{2.3}  % LMC max curve difference among seeds (%)
\newcommand{\LmcDR}{3.4}  % LMC Delta_R in-sample (A/AV, UV, %)
\newcommand{\LmcDRK}{6.9}  % LMC Delta_R in-sample (k-space, UV, %)
\newcommand{\LmcDRKOptnir}{1.7}  % LMC Delta_R k-space optical+NIR (%)
\newcommand{\LmcDRSeedHi}{3.47}  % LMC Delta_R seed range high
\newcommand{\LmcDRSeedLo}{3.45}  % LMC Delta_R seed range low
\newcommand{\LmcDigMean}{-0.001}  % LMC digitisation mean residual (A/AV)
\newcommand{\LmcDigRms}{0.11}  % LMC digitisation median RMS (A/AV)
\newcommand{\LmcEnvHiPct}{11}  % LMC bootstrap 16-84 half-width, max over x, at R = 3.96 (%)
\newcommand{\LmcEnvLoPct}{5}  % LMC bootstrap 16-84 half-width, max over x, at R = 3.15 (%)
\newcommand{\LmcFigThreeFvePct}{21}  % LMC Fig. 3: variance of A(2400)/A(V) explained by 1 + <k>/R (%)
\newcommand{\LmcFwhm}{1.23}  % LMC bump FWHM = 2 sqrt(gamma)
\newcommand{\LmcGZeroThreeerrDR}{3.4}  % g03err/LMC Delta_R (A/AV)
\newcommand{\LmcKRecomputed}{0.080}  % LMC A(K)/A(V) from the sightlines
\newcommand{\LmcKRecomputedErr}{0.016}  % its standard error
\newcommand{\LmcLooDR}{4.5}  % LMC Delta_R leave-one-out (A/AV, %)
\newcommand{\LmcLooDRK}{8.0}  % LMC Delta_R leave-one-out (k, %)
\newcommand{\LmcLooStat}{0.24}  % LMC leave-one-out median rms_rphot
\newcommand{\LmcMedRmsRphot}{0.19}  % LMC median RMS at R_phot (A/AV)
\newcommand{\LmcNCal}{9}  % LMC calibrating sightlines
\newcommand{\LmcNGzero}{10}  % G03 LMC average sample size
\newcommand{\LmcNWithinTenKopt}{9}  % LMC sightlines with |R_fit/R_phot - 1| <= 10 % (k_optnir)
\newcommand{\LmcNWithinTenKuv}{6}  % LMC sightlines with |R_fit/R_phot - 1| <= 10 % (k_uv)
\newcommand{\LmcNullDR}{9.1}  % LMC null model Delta_R (A/AV)
\newcommand{\LmcNullDRK}{3.5}  % LMC null Delta_R k-space (median R_phot of the others)
\newcommand{\LmcPermDR}{3.7}  % LMC permutation median Delta_R (A/AV)
\newcommand{\LmcPermPTwosf}{0.44}  % LMC permutation p-value (A/AV) 2 sig figs
\newcommand{\LmcResidMedMax}{+0.17}  % LMC median residual at R_phot, maximum over x
\newcommand{\LmcResidMedMin}{-0.10}  % LMC median residual at R_phot, minimum over x
\newcommand{\LmcRvAvg}{3.395}  % LMC best-fit R(V) of the average (full curve)
\newcommand{\LmcRvAvgTwodp}{3.39}  % LMC best-fit R(V) of the average (full curve) 2 decimal places
\newcommand{\LmcRvAvgDev}{0.4}  % LMC |best-fit - nominal| (%)
\newcommand{\LmcRvAvgErr}{0.016}  % LMC its error
\newcommand{\LmcRvAvgPrintedTwosf}{3.4}  % LMC R(V) of average with C2 point as printed 2 sig figs
\newcommand{\LmcRvSpanOverSig}{3.9}  % LMC R(V) span of the sample in units of the median photometric error
\newcommand{\LmcScatEight}{0.63}  % LMC scatter (16-84 half-width) at x = 8
\newcommand{\LmcScatFour}{0.11}  % LMC scatter (16-84 half-width) at x = 4
\newcommand{\LmcScatGrowth}{5.5}  % LMC scatter growth: half 16-84 width at x = 8 over x = 4 (unrounded widths)
\newcommand{\LmcXeightsevenDR}{3.4}  % x87/LMC Delta_R (A/AV)
\newcommand{\LmctwoBootNNc}{7}  % LMC2 bootstrap replicates not converged
\newcommand{\LmctwoCcmOptnirChi}{0.89}  % LMC2: CCM optical-NIR reduced chi2 to the average (x <= 3.3, C2 points out, dof N-1)
\newcommand{\LmctwoCcmOptnirChiPrinted}{3.6}  % LMC2: same with the C2 point as printed
\newcommand{\LmctwoCcmStat}{0.48}  % LMC2 CCM MW median rms at R_phot
\newcommand{\LmctwoChiAvgFullTwosf}{0.2}  % LMC2 chi2 to the average, full curve (C2 points out) 2 sig figs
\newcommand{\LmctwoChiAvgPrinted}{0.79}  % LMC2 full chi2 with C2 point as printed
\newcommand{\LmctwoChiAvgUvTwodp}{0.06}  % LMC2 chi2 to the average, UV (dof N-1) 2 decimal places
\newcommand{\LmctwoCurveSeedPct}{0.6}  % LMC2 max curve difference among seeds (%)
\newcommand{\LmctwoDR}{2.8}  % LMC2 Delta_R in-sample (A/AV, UV, %)
\newcommand{\LmctwoDRK}{21.6}  % LMC2 Delta_R in-sample (k-space, UV, %)
\newcommand{\LmctwoDRKOptnir}{5.3}  % LMC2 Delta_R k-space optical+NIR (%)
\newcommand{\LmctwoDRSeedHi}{2.80}  % LMC2 Delta_R seed range high
\newcommand{\LmctwoDRSeedLo}{2.79}  % LMC2 Delta_R seed range low
\newcommand{\LmctwoDigMean}{+0.009}  % LMC2 digitisation mean residual (A/AV)
\newcommand{\LmctwoDigRms}{0.14}  % LMC2 digitisation median RMS (A/AV)
\newcommand{\LmctwoEnvHiPct}{8}  % LMC2 bootstrap 16-84 half-width, max over x, at R = 3.41 (%)
\newcommand{\LmctwoEnvLoPct}{19}  % LMC2 bootstrap 16-84 half-width, max over x, at R = 1.68 (%)
\newcommand{\LmctwoFigThreeFvePct}{65}  % LMC2 Fig. 3: variance of A(2400)/A(V) explained by 1 + <k>/R (%)
\newcommand{\LmctwoFwhm}{0.85}  % LMC2 bump FWHM = 2 sqrt(gamma)
\newcommand{\LmctwoGZeroThreeerrDR}{3.1}  % g03err/LMC2 Delta_R (A/AV)
\newcommand{\LmctwoHRecomputed}{0.151}  % LMC2 A(H)/A(V) from the sightlines
\newcommand{\LmctwoHRecomputedErr}{0.020}  % its standard error
\newcommand{\LmctwoLooDR}{4.2}  % LMC2 Delta_R leave-one-out (A/AV, %)
\newcommand{\LmctwoLooDRK}{31.2}  % LMC2 Delta_R leave-one-out (k, %)
\newcommand{\LmctwoLooStat}{0.23}  % LMC2 leave-one-out median rms_rphot
\newcommand{\LmctwoMedRmsRphot}{0.22}  % LMC2 median RMS at R_phot (A/AV)
\newcommand{\LmctwoMedSignedDevAuv}{-2.8}  % LMC2 median signed (R_fit/R_phot - 1), A/AV UV (%)
\newcommand{\LmctwoNBelowAuv}{7}  % LMC2 sightlines with R_fit < R_phot (A/AV UV)
\newcommand{\LmctwoNCal}{8}  % LMC2 calibrating sightlines
\newcommand{\LmctwoNGzero}{9}  % G03 LMC2 sample size (incl. Sk -69 256)
\newcommand{\LmctwoNWithinTenKopt}{5}  % LMC2 sightlines with |R_fit/R_phot - 1| <= 10 % (k_optnir)
\newcommand{\LmctwoNWithinTenKuv}{2}  % LMC2 sightlines with |R_fit/R_phot - 1| <= 10 % (k_uv)
\newcommand{\LmctwoNullDR}{8.2}  % LMC2 null model Delta_R (A/AV)
\newcommand{\LmctwoNullDRK}{7.7}  % LMC2 null Delta_R k-space (median R_phot of the others)
\newcommand{\LmctwoPermDR}{3.0}  % LMC2 permutation median Delta_R (A/AV)
\newcommand{\LmctwoPermPTwosf}{0.24}  % LMC2 permutation p-value (A/AV) 2 sig figs
\newcommand{\LmctwoResidMedMax}{+0.21}  % LMC2 median residual at R_phot, maximum over x
\newcommand{\LmctwoResidMedMin}{-0.04}  % LMC2 median residual at R_phot, minimum over x
\newcommand{\LmctwoRvAvg}{2.814}  % LMC2 best-fit R(V) of the average (full curve)
\newcommand{\LmctwoRvAvgTwodp}{2.81}  % LMC2 best-fit R(V) of the average (full curve) 2 decimal places
\newcommand{\LmctwoRvAvgDevTwosf}{2}  % LMC2 |best-fit - nominal| (%) 2 sig fig
\newcommand{\LmctwoRvAvgErr}{0.069}  % LMC2 its error
\newcommand{\LmctwoRvAvgPrintedTwosf}{2.8}  % LMC2 R(V) of average with C2 point as printed 2 sig figs
\newcommand{\LmctwoScatEight}{0.45}  % LMC2 scatter (16-84 half-width) at x = 8
\newcommand{\LmctwoScatFourTwosf}{0.2}  % LMC2 scatter (16-84 half-width) at x = 4 2 sig figs
\newcommand{\LmctwoScatGrowth}{2.3}  % LMC2 scatter growth: half 16-84 width at x = 8 over x = 4 (unrounded widths)
\newcommand{\LmctwoXeightsevenDR}{2.4}  % x87/LMC2 Delta_R (A/AV)
\newcommand{\NBoot}{200}  % bootstrap replicates
\newcommand{\NMc}{1000}  % R_phot Monte Carlo draws
\newcommand{\NPerm}{200}  % permutation replicates
\newcommand{\NSeeds}{5}  % DE seeds per step
\newcommand{\QcutPct}{30}  % quality cut on fractional error (%)
\newcommand{\RvFracErrMax}{25}  % largest sigma(R_phot)/R_phot (%)
\newcommand{\RvFracErrMin}{4}  % smallest sigma(R_phot)/R_phot over the calibrating sightlines (%)
\newcommand{\RvHi}{8}  % R(V) fit upper bound
\newcommand{\RvLo}{1}  % R(V) fit lower bound
\newcommand{\SeedTiePp}{0.01}  % P4 tie tolerance (percentage points)
\newcommand{\SkTwozerosixOffset}{1.0}  % Sk -69 206: mean digitised minus G03 FM90 (A/AV, x > 3)
\newcommand{\SmcCcmOptnirChi}{1.03}  % SMC: CCM optical-NIR reduced chi2 to the average (x <= 3.3, C2 points out, dof N-1)
\newcommand{\SmcCcmStat}{11.39}  % SMC CCM MW median chi2 at R_phot
\newcommand{\SmcCcmregChi}{53}  % CCM-regression SMC chi2 to the average (UV)
\newcommand{\SmcCcmregDRTwosf}{11}  % CCM-regression SMC Delta_R in-sample 2 sig figs
\newcommand{\SmcCcmregLooDR}{11.7}  % CCM-regression SMC Delta_R leave-one-out
\newcommand{\SmcChiAvgFullTwosf}{1.8}  % SMC chi2 to the average, full curve (C2 points out) 2 sig figs
\newcommand{\SmcChiAvgUvTwosf}{2.1}  % SMC chi2 to the average, UV (dof N-1) 2 sig figs
\newcommand{\SmcCurveSeedPct}{1.1}  % SMC max curve difference among seeds (%)
\newcommand{\SmcDR}{3.7}  % SMC Delta_R in-sample (A/AV, UV, %)
\newcommand{\SmcDRK}{23.2}  % SMC Delta_R in-sample (k-space, UV, %)
\newcommand{\SmcDRKOptnir}{37.4}  % SMC Delta_R k-space optical+NIR (%)
\newcommand{\SmcDRSeedHi}{3.73}  % SMC Delta_R seed range high
\newcommand{\SmcDRSeedLo}{3.72}  % SMC Delta_R seed range low
\newcommand{\SmcEnvHiPct}{12}  % SMC bootstrap 16-84 half-width, max over x, at R = 5.6 (%)
\newcommand{\SmcEnvLoPct}{5}  % SMC bootstrap 16-84 half-width, max over x, at R = 2 (%)
\newcommand{\SmcFatwoLimTex}{$1 \times 10^{-4}$}  % SMC |fa2|, |fb2| limit (Latex style)
\newcommand{\SmcFigThreeFvePct}{64}  % SMC Fig. 3: variance of A(2400)/A(V) explained by 1 + <k>/R (%)
\newcommand{\SmcFwhm}{0.74}  % SMC bump FWHM = 2 sqrt(gamma)
\newcommand{\SmcLooDR}{4.8}  % SMC Delta_R leave-one-out (A/AV, %)
\newcommand{\SmcLooDRK}{25.2}  % SMC Delta_R leave-one-out (k, %)
\newcommand{\SmcLooStat}{1.94}  % SMC leave-one-out median chi2_rphot
\newcommand{\SmcMcDR}{5.3}  % SMC Delta_R, R_phot Monte Carlo median (A/AV)
\newcommand{\SmcMcDRHi}{6.3}  % 84th percentile
\newcommand{\SmcMcDRLo}{4.3}  % 16th percentile
\newcommand{\SmcMedChiRphot}{1.91}  % SMC median reduced chi2 at R_phot (UV, dof N)
\newcommand{\SmcNCal}{15}  % SMC calibrating sightlines
\newcommand{\SmcNChiLtTwo}{8}  % SMC sightlines with chi2 < 2 at R_phot
\newcommand{\SmcNKeepH}{1}  % SMC calibrating sightlines keeping H
\newcommand{\SmcNKeepJ}{5}  % SMC calibrating sightlines keeping J
\newcommand{\SmcNKeepK}{0}  % SMC calibrating sightlines keeping K
\newcommand{\SmcNRvGtFourpteight}{3}  % SMC sightlines with R_phot > 4.8
\newcommand{\SmcNSightlinesGtwofour}{32}  % SMC sightlines in G24 (16 steep + 16 others)
\newcommand{\SmcNSteep}{16}  % G24 steep SMC sightlines (before C1)
\newcommand{\SmcNWithinTenKopt}{6}  % SMC sightlines with |R_fit/R_phot - 1| <= 10 % (k_optnir)
\newcommand{\SmcNWithinTenKuv}{4}  % SMC sightlines with |R_fit/R_phot - 1| <= 10 % (k_uv)
\newcommand{\SmcNptsZeroPct}{12.9}  % G24 NPTS = 0 rows dropped (% of points)
\newcommand{\SmcNullDR}{7.2}  % SMC null model Delta_R (A/AV)
\newcommand{\SmcNullDRK}{18.8}  % SMC null Delta_R k-space (median R_phot of the others)
\newcommand{\SmcPermDR}{5.6}  % SMC permutation median Delta_R (A/AV)
\newcommand{\SmcPermPTwosf}{0.13}  % SMC permutation p-value (A/AV) 2 sig figs
\newcommand{\SmcResidMedMax}{+0.16}  % SMC median residual at R_phot, maximum over x
\newcommand{\SmcResidMedMin}{-0.13}  % SMC median residual at R_phot, minimum over x
\newcommand{\SmcRvAvg}{3.015}  % SMC best-fit R(V) of the average (full curve)
\newcommand{\SmcRvAvgTwodp}{3.02}  % SMC best-fit R(V) of the average (full curve) 2 decimal places
\newcommand{\SmcRvAvgDev}{0.2}  % SMC |best-fit - nominal| (%)
\newcommand{\SmcRvAvgErr}{0.004}  % SMC its error
\newcommand{\SmcScatEight}{0.68}  % SMC scatter (16-84 half-width) at x = 8
\newcommand{\SmcScatFour}{0.21}  % SMC scatter (16-84 half-width) at x = 4
\newcommand{\SmcScatGrowth}{3.2}  % SMC scatter growth: half 16-84 width at x = 8 over x = 4 (unrounded widths)
\newcommand{\SmcXeightsevenDR}{3.7}  % x87/SMC Delta_R (A/AV)
\newcommand{\SmcfivethreenineeightChi}{1.2}  % smc5-000398 reduced chi2 at R_phot
\newcommand{\StarNineRv}{2.92}  % MR12 Star 9 photometric R(V)
\newcommand{\StarNineRvErr}{1.90}  % its uncertainty
\newcommand{\XMax}{8}  % fit range upper limit (micron^-1)

\defcitealias{CCM89}{CCM}
\defcitealias{FM90}{FM90}

\graphicspath{ {./figs/} } % Define path to put your plots, figures, etc...
\title[Analytic Magellanic Cloud extinction curves]{One-parameter families of analytic extinction curves for Magellanic Cloud dust}

\author[S. Sandhya and V. Khaire]{
Sanil Sandhya,$^1$
Vikram Khaire$^2$
\vspace{10pt} \\
$^{1}$Indian Institute of Space Science \& Technology, Thiruvananthapuram, Kerala  695547, India\\
$^{2}$Department of Physics, Indian Institute of Technology Tirupati, Andhra Pradesh 517619, India 
}
\date{Accepted XXX. Received YYY; in original form ZZZ}

\pubyear{\the\year{}}

\begin{document}
\label{firstpage}
\pagerange{\pageref{firstpage}--\pageref{lastpage}}
\maketitle

\begin{abstract}
The average extinction curves of the Small and Large Magellanic Clouds (SMC and LMC) are widely used as templates for dust extinction in low-metallicity environments, including those beyond the Magellanic Clouds. 
These are fixed averages and cannot account for sightline-to-sightline variations. 
We present analytic, $R(V)$-dependent parameterisations of the SMC, LMC, and LMC Supershell (LMC2) extinction curves over 0.125--2.2\,$\mu$m.
We retain the optical and near-infrared segments of the \citet{CCM89} relation, and independently refit its ultraviolet coefficients for each extinction curve. 
The calibrations use \SmcNCal\ SMC, \LmcNCal\ LMC, and \LmctwoNCal\ LMC2 sightlines with photometrically determined $R(V)$ values. 
Each parameterisation reproduces its corresponding published average extinction curve.
For the SMC, the curve evaluated at the photometric $R(V)$ reproduces the ultraviolet extinction with a median reduced $\chi^2$ of \SmcMedChiRphot, versus \SmcCcmStat\ for the Milky Way relation.
Moreover, fitting the ultraviolet extinction alone recovers the photometric $R(V)$ of sightlines excluded from the calibration to within 4--5 per cent. 
However, permutation and null-model tests show this apparent agreement arises from the calibration rather than independent information in the ultraviolet extinction.
Thus, these relations should be interpreted as $R(V)$-parameterised extensions of the published average curves, applicable only within the $R(V)$ ranges spanned by their respective calibration samples. 
Any $R(V)$ inferred using these relations is consequently tied to the photometric $R(V)$ scale of the corresponding sample. 
We make the parameterisations publicly available as Python code.
\end{abstract}

\begin{keywords}
Magellanic Clouds -- dust, extinction -- galaxies: ISM
\end{keywords}

%%%%%%%%%%%%%%%%%%%%%%%%%%%%%%%%%%%%%%%%%%%%%%%%%%

%%%%%%%%%%%%%%%%% BODY OF PAPER %%%%%%%%%%%%%%%%%%

\section{Introduction}
\label{sec:intro}
\begin{figure*}
    \centering
    \includegraphics[width=\textwidth]{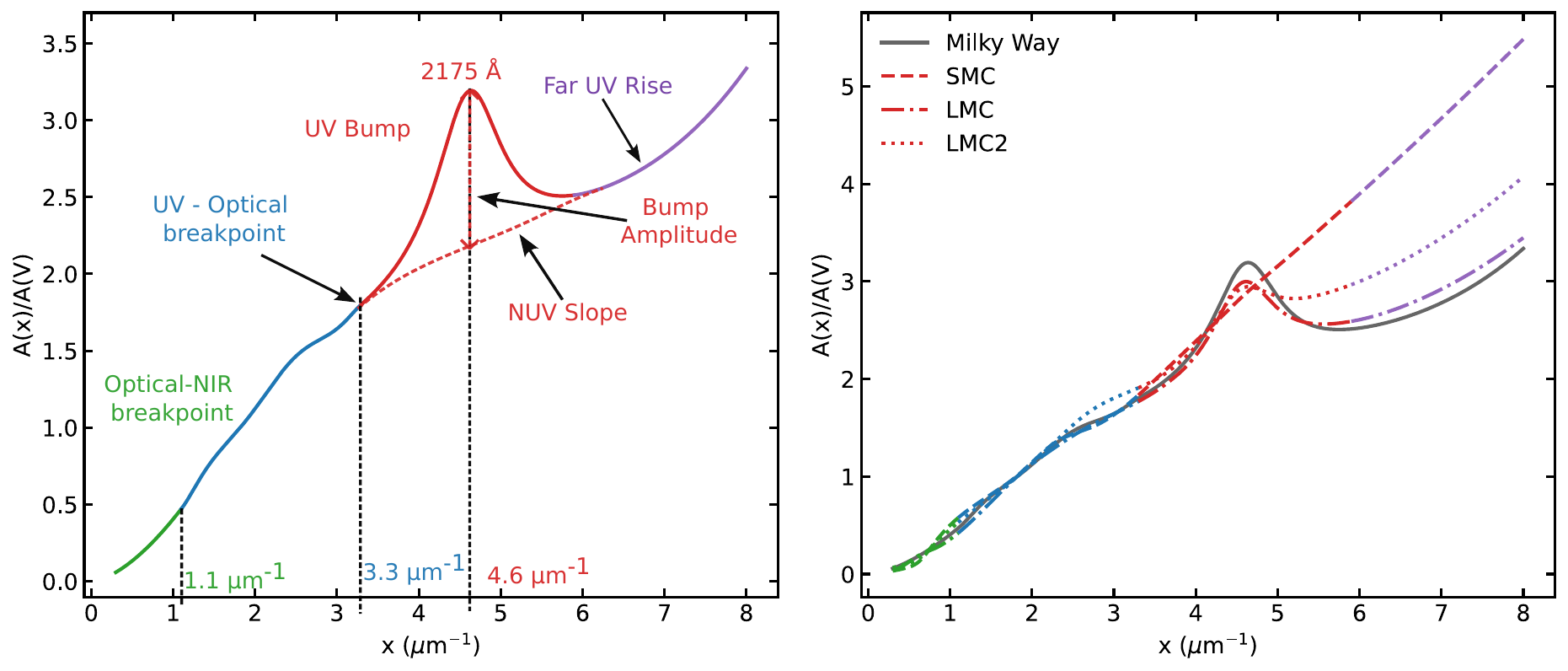}
    \caption{Extinction curve $A(x)/A(V)$ versus $x$. The \emph{left-hand panel} shows the parts of an extinction curve, illustrated using the \protect\citetalias{CCM89} extinction curve at $R(V) = 3.1$: the NIR (green), optical (blue), near-UV including the 2175~\AA \, bump in red and the far-UV rise in purple. The vertical dotted lines mark the break point between the optical-NIR, at 1.1 $\mu \mathrm{m}^{-1}$, and the UV-optical at 3.3 $\mu \mathrm{m}^{-1}$. The \emph{right-hand panel} shows the Milky Way (\protect\citetalias{CCM89}, $R(V) = 3.1$), SMC \protect\citep{Gordon24}, LMC and LMC2 \protect\citep{Gordon03} extinction contrasted against each other. The SMC extinction curve has the steepest UV slope and far-UV rise with a negligible bump. The LMC2 extinction curve has a shallower UV slope than the SMC and a significant bump. The LMC and Milky Way have the shallowest UV slope. The LMC extinction curve has a higher UV bump amplitude than the LMC2, but less than the Milky Way.}
    \label{fig:info}
\end{figure*}
Anyone who corrects an observation for interstellar dust, 
whether the spectrum of a reddened star in a nearby galaxy, the afterglow of a gamma-ray burst, or the spectral energy distribution (SED) of a high-redshift or a model galaxy, has to choose an extinction curve. 
For dust like that of the Milky Way, the choice is fairly simple. 
One can choose the relation of \citet[hereafter \citetalias{CCM89}]{CCM89} which describes a whole family of curves through a single parameter, the total-to-selective extinction $R(V) = A(V)/E(B-V)$, that can be fitted to the data. 
For dust like that of the Magellanic Clouds, which is widely used as a template for dust in low-metallicity environments, there is no equivalent extinction curve family. 
In their standard form, the Small Magellanic Cloud (SMC), Large Magellanic Cloud (LMC) and LMC Supershell (LMC2) extinction curves exist only as fixed averages, and a user whose sightline has a different $R(V)$ has nothing to adjust. This paper provides that missing family of extinction curves.

Extinction curves are traditionally measured with a method known as the pair method, in which the SED of a dust-reddened star is compared with that of an unreddened star of the same spectral type and luminosity class. The method dates back to \citet{Stebbins39} and was extended to the ultraviolet (UV) by \citet{Stecher65}, and \citet{Massa83} describe it in its modern form. 
However, the comparison stars themselves are often weakly reddened because of the ubiquitous presence of dust in the interstellar medium; the method is of limited use for low-extinction sightlines such as those at high Galactic latitude \citep{Massa83, Salim20}. 
Therefore, more recent works replace the comparison star with a synthetic SED calculated from model atmospheres of stars \citep{Fitzpatrick05, Fitzpatrick19}. 
Because this pair method needs resolved stars, for a long time the extinction curves were available only for the Milky Way \citep{Seaton79}, the LMC \citep{Clayton85, Fitzpatrick86}, the SMC \citep{Lequeux82, Prevot84} and Andromeda \citep[M31;][]{Bianchi96}. 
Within the LMC, sightlines towards the 30~Doradus region were found to differ from those elsewhere in the galaxy, with a weaker 2175\,\AA\ bump and a stronger far-UV rise \citep{Clayton85, Fitzpatrick85}. Later,
\citet{Misselt99} showed that the sightlines with very weak 2175\,\AA\ bumps lie in or near the LMC supergiant shell, on the south-east side of 30~Doradus, and the average curve of these sightlines is now referred to as the LMC Supershell or LMC2 extinction curve. 
The standard reference LMC and LMC2 curves are those of \citet{Gordon03}, and the SMC curve was recently recalculated from a much larger sample by \citet{Gordon24}.

The UV extinction curves have since been measured for growing samples of sightlines in M31 \citep{Clayton15, Clayton25} and, for the first time, in M33 \citep{Gordon26}, and photometric studies have mapped extinction more widely across M33 \citep{Wang22}. 
Furthermore, where individual stars cannot be resolved, extinction can be measured against bright background sources with known intrinsic spectra, such as quasars and gamma-ray-burst afterglows \citep{York06, Stratta07, Eliasdottir09, Zafar11}, and the Milky Way, LMC and SMC curves are the usual points of comparison in such work. 
In galaxies with unresolved stars, the observed flux decrement also depends on the relative geometry of dust and stars and on scattering into and out of the line of sight. This is described by an attenuation curve \citep{Calzetti00, Calzetti01} rather than an extinction curve. 
Attenuation curves can differ significantly from the underlying extinction curve. Attenuation curves are typically greyer, often show a weaker 2175\,\AA\ bump, vary from galaxy to galaxy \citep[e.g.][]{Witt00, Salim20} and may not directly trace the intrinsic dust grain properties.
In practice, the \citet{Calzetti00} attenuation curve and the Milky Way, LMC and SMC extinction curves are all widely used to correct for dust in unresolved galaxies \citep{Salim20}, in models of galaxies from cosmological simulations \citep[e.g.][]{Kimm13, Behera26}, and in estimates of globally averaged quantities such as the cosmic star formation rate density and the extragalactic background light \citep[e.g.][]{Madau14, Khaire15, Khaire19}.
The Magellanic extinction curves are therefore used far beyond the Magellanic Clouds themselves, and this is why their form matters.

Each extinction curve is distinct from others in its shape, reflecting differences in properties of dust along the line of sight. 
The left-hand panel of Figure~\ref{fig:info} shows the parts of an extinction curve, in the standard form of $x$ (inverse wavelength) versus the normalised extinction value $A(x)/A(V)$ at the $V$ band, that are usually used to describe it: the optical and near-infrared (NIR) rise, the 2175\,\AA\ bump and the far-UV rise. 
Their shapes are often summarised by the UV slope, $A(1500\,\text{\AA})/A(3000\,\text{\AA})$, the UV-optical slope, $A(1500\,\text{\AA})/A(V)$, and the strength of the bump \citep{Salim20}. 
The right-hand panel compares the four reference curves, Milky Way, LMC, LMC2 and SMC. 
The SMC curve is the steepest and has almost no bump, the Milky Way curve is the shallowest and has the strongest bump, and all the curves are much more alike in the optical and NIR than in the UV.  
This is consistent with the finding that Magellanic Cloud and Milky Way extinction differ mainly in the UV \citep{Gordon03, Salim20}. 
The slope of a curve is related to the size distribution of the grains \citep{Weingartner01}, which in turn depends on the physical conditions of the surroundings. For example, small grains and polycyclic aromatic hydrocarbons (PAHs) can be destroyed by high-energy UV radiation, by sputtering in shock-heated gas and by grain-grain collisions \citep{Bocchio14}. 
The same processes can destroy grains responsible for the 2175\,\AA\ bump, while grains can regrow via coagulation and gas accretion in cold, dense clouds \citep[see review by][]{Galliano18}.

Because the shape of an extinction curve appears to depend more on local conditions than on global properties of the host galaxy such as metallicity \citep{Clayton25, Gordon26}, the same types of curves turn up in very different places. 
For example, the SMC-like extinction, first measured in the star-forming SMC Bar \citep{Prevot84}, has also been found towards HD\,204827 in the Milky Way cluster Trumpler~37 \citep{Valencic03}. 
Also, extinction curves with weak bumps and steep far-UV rises, resembling the LMC2 curve, appear along distant, low-density Milky Way sightlines whose gas shows forbidden velocities, suggestive of shocks \citep{Clayton00}. 
Models of dust evolution have been used to explain how grain size, composition and environment combine to produce these shapes \citep{Bekki15, Asano14, Hirashita14}. 
For this paper, the point is a more practical one. ``SMC-like'' and ``LMC2-like'' describe kinds of dust, not the dust of particular galaxies, and an astronomer working on a Milky Way cluster or a sightline in M31 or any other observed galaxy may well need to fit them.

To use any of these extinction curves on new data, one needs it in parametric form, and there are two forms that are commonly used: 
the \citet[][hereafter \citetalias{FM90}]{FM90} form and the \citetalias{CCM89} form.
The \citetalias{FM90} form, which builds on the far-UV analysis of \citet{FM88}, describes the UV wavelengths between 1150 and 3030\,\AA\ with six parameters: a linear term (intercept and slope), the central wavelength, width and amplitude of the bump, and the amplitude of the far-UV rise. 
This form is flexible enough to fit almost every measured extinction curve in the UV and is therefore used extensively for sightlines in the Milky Way and the Local Group \citep[e.g.][]{Valencic03, Cartledge05, Maiz12, Brands23}. 
However, it stops at 3030\,\AA, and at longer wavelengths the curves are obtained by interpolating through discrete anchor points in the optical and NIR regime \citep{F99, Gordon03}. 
The \citetalias{CCM89} extinction curve makes the opposite trade-off. It covers the far-UV to the NIR with one parameter, $R(V)$, so that the optical slope, the bump and the far-UV rise all change together, and most Milky Way sightlines follow it closely at their own $R(V)$. For example, \citet{Valencic04} find this to be true for 93 per cent of 417 sightlines \citep[see also \citealt{Clayton00}; but see][]{Fitzpatrick07}. 
Parametric extinction and attenuation curves, including CCM-type relations, are available in widely used SED-fitting codes such as Prospector \citep{Leja17, Johnson21}, and studies such as \citet{F99}, \citet{Fitzpatrick19} and \citet{Gordon23} have since provided further $R(V)$-dependent relations for the Milky Way.
But these relations describe Milky Way dust only, and the UV extinction of most Magellanic Cloud sightlines departs from them \citep{Gordon03}. 
Therefore, a user encountering Magellanic-type dust is left with two unsatisfactory options: a flexible form that covers only the UV, or a complete one calibrated on the wrong dust properties.

Several studies have addressed parts of this gap. 
\citet{Pei92} provided analytic fits to the mean Milky Way, LMC and SMC curves, but these are fixed curves with no parameters for shape, so they cannot be adapted to individual sightlines. 
\citet{Maiz14} derived a family of optical and NIR extinction laws for 30~Doradus, parameterised by $R_{5495}$, which is a monochromatic equivalent of $R(V)$ \citep{Maiz14, Brands23}. 
However, this is not calibrated in the UV. 
\citet{Wang23} derived \citetalias{CCM89}-type, $R(V)$-dependent optical-to-infrared curves for the LMC and SMC from red supergiants and classical Cepheids, but these too do not extend into the UV. 
\citet{Brands23} built a NIR-to-UV curve for 50 stars in R136, the central cluster of 30~Doradus, combining the optical and NIR shape of \citet{Maiz14}, written in the spline-point form of \citet{F99}, with an \citetalias{FM90}-type UV segment. 
Importantly for us, they fitted the strength of the UV extinction and the far-UV curvature independently of $R_{5495}$, and found that the high $R_{5495}$ towards R136 is accompanied by relatively strong UV extinction; i.e., in R136, the UV extinction is inconsistent with the Galactic $R(V)$ dependence.

Another way is to add parameters, either by mixing an $R(V)$-dependent Milky Way curve with an SMC-like component, as done in the BEAST model
of \citet{Gordon16}, or through an additional shape parameter given by \citet{Zagury07}. 
The BEAST model has since been used to measure the extinction towards a large number of stars in the Magellanic Clouds \citep{YMJ25, Lindberg25}. 
In that model, the SMC-like component is fixed, whereas our work here provides an $R(V)$ dependence within each Magellanic dust type.
Recent UV spectroscopy also suggests that a second parameter is needed. 
From the 22 SMC sightlines with reliable curves (of 32 measured), \citet{Gordon24} find that the UV shape parameters vary together as a family, but that most SMC curves are not described by the Milky Way $R(V)$ relations. 
Instead, the UV slope correlates with the gas-to-dust ratio, $N({\rm HI})/A(V)$, which \citet{Gordon24} suggest as the basis of a two-parameter relation together with $R(V)$. 
\citet{Gordon26} conclude for M33 that $R(V)$ and the gas-to-dust ratio are both likely needed, and \citet{Clayton25} place the new M31 curves within a broader family of extinction curves in the Local Group. 
Two-parameter descriptions of this kind are better motivated physically. 
Their drawback for a user is that the second parameter needs a gas column, which is often not available, for instance, for a gamma-ray-burst absorber or an unresolved stellar population. 
When all one has is an extinction curve or a set of photometry, what is needed is a family with a single free parameter within each type of curve.

To our knowledge, no such family of extinction curves exists for Magellanic Cloud dust. What one ideally needs is a single-parameter extinction curve covering the far-UV to the NIR, calibrated on Magellanic rather than Milky Way sightlines, that can be fitted to an individual sightline. 
That is what we provide here. 
We build this upon the \citetalias{CCM89} relation, taking it as a practical starting point. 
We keep its optical and NIR segments unchanged, and refit only its UV segment separately to the SMC, LMC and LMC2 curves. 
This results in three families of extinction curves, each with $R(V)$ as a single free parameter.
We treat them as empirical prescriptions within each family. 
We do not assume that Magellanic Cloud dust follows the same physical $R(V)$ relation as Milky Way dust, and the results of \citet{Gordon24} and \citet{Brands23} show that in general it does not. 
For a user, the result is a drop-in replacement for the fixed SMC, LMC and LMC2 extinction templates. 
Given the $R(V)$ of a sightline, the curves predict its extinction from the far-UV to the NIR. On the other hand, given a measured curve, they return the best-fitting $R(V)$ value within a named family; as we show in Section~\ref{ssec:rv_source}, this $R(V)$ is tied to the photometric $R(V)$ scale of the calibrating sightlines rather than being an independent measurement.
The curves are released as Python code, and we intend to contribute them to the \texttt{dust\_extinction} package\footnote{\url{https://github.com/karllark/dust_extinction}} \citep{Gordon24JOSS}.

The paper is organised as follows. 
Section~\ref{sec:data} describes the data. 
Section~\ref{sec:CCM} sets out the functional form and our reasons for retaining the \citetalias{CCM89} optical and NIR segments, and 
Section~\ref{sec:method} describes how the UV coefficients were obtained. 
Section~\ref{sec:results_disc} tests the curves, asks where their $R(V)$ information comes from, and states their limitations. 
Section~\ref{sec:usage} explains how to use them, with a worked example, and Section~\ref{sec:summary} summarises.

\section{Data} \label{sec:data}

Building and testing an $R(V)$-dependent family of extinction curves requires three things: the published average extinction curves, the individual sightlines that were used to construct those, and independent measurements of $R(V)$. 
The average extinction curve is used to constrain the shape of the curve, while the sightlines and their $R(V)$ values are used to calibrate the fit coefficients so that the functional form can predict the $V$-band normalised extinction for a given $R(V)$ that lies within the range for which we have data. 

For the SMC, we used the data made publicly available by \citet{Gordon24}\footnote{\url{https://zenodo.org/records/11187458}}. 
The data consist of extinction along \SmcNSightlinesGtwofour\ sightlines within the SMC that were derived using spectroscopic observations of OB-type stars in the UV region (1150~\AA \, to 3100~\AA), obtained using the Space Telescope Imaging Spectrograph (STIS) aboard the Hubble Space Telescope and the International Ultraviolet Explorer (IUE). 
They supplemented the UV data with optical and NIR photometry compiled from the literature. 
The \SmcNSightlinesGtwofour\ sightlines have extinction curves of different profiles: \SmcNSteep\ have steep UV slopes with a negligible 2175~\AA~bump,
4 have a shallow UV slope with a significant bump, 2 have a flat UV extinction with a weak or absent bump, and 10 are categorised as unreliable because they have low $E(B-V)$ values. 
The sample of \SmcNSteep\ extinction curves with a steep UV slope was used by \citet{Gordon24} to derive the average extinction curve. From this sample we exclude one sightline, MR~12~Star~9, from the calibration because its photometric $R(V)$ of \StarNineRv~$\pm$~\StarNineRvErr\ is essentially unconstrained and so cannot calibrate an $R(V)$ dependence. Therefore, we are left with a set of \SmcNCal\ sightlines from which we draw the SMC calibration sample. 

The data are provided in FITS files, both with and without correction for Milky Way foreground dust.
The extinction is given in the form $k(x) \equiv E(\lambda -V)/E(B-V)$ with the $R(V)$ and $A(V)$ values given in the header.
We used the foreground-corrected data and converted the normalisation to V band using the relation,
\begin{equation}
\label{eq:v_norm}
    \frac{A(\lambda)}{A(V)} = \frac{1}{R(V)} \, \frac{E(\lambda -V)}{E(B-V)} +1 \,\, .
\end{equation}
The FITS files also contain rows flagged as having no valid measurement (\texttt{NPTS}~$=0$, with zero uncertainty); we remove them (\SmcNptsZeroPct\ per cent of the points). 
The uncertainty of each point in $A(x)/A(V)$ is calculated by dividing the measurement uncertainty of $k(x)$ by $R(V)$; we account for the error in $R(V)$ separately instead of propagating it at this stage (see Section~\ref{ssec:limitations}).  
We then remove points with fractional uncertainties above \QcutPct\ per cent. 
This cut removes no UV point but most of the NIR photometry: of the \SmcNCal\ calibrating sightlines, this constraint removes the $K$~band points of all the sightlines, the $H$~band points of 14 sightlines and the $J$~band points of 10 sightlines.   
We use all UV points with $x \leq$~\XMax~$\mu \mathrm{m}^{-1}$.

For the LMC and LMC2 extinction curves, we digitised the data from Figures 3 and 4 of \citet{Gordon03} since the tabulated versions were not available at the time of analysis. To validate the digitisation we performed a few simple tests, described below. We find that, comparing the digitised data at $x > 3\, \mu \mathrm{m}^{-1}$ to the \citetalias{FM90} fits of \citet{Gordon03} to the corresponding sightlines gives mean residuals in $A(x)/A(V)$ of \LmcDigMean\ in the LMC data and \LmctwoDigMean\ in the LMC2 data. The corresponding median RMS residuals are \LmcDigRms\ and \LmctwoDigRms. 
The RMS also includes deviations of the data itself from the \citetalias{FM90} fits, so it is an upper limit on the digitisation error, but it is comparable to the sightline-to-sightline scatter (Section~\ref{ssec:limitations}; Figure~\ref{fig:residual}).
Extinction in these figures is also given in the form of $k(x)$, so they were converted to $A(x)/A(V)$ using the digitised data and $R(V)$ values taken from Table 3 of \citet{Gordon03} in Equation~\ref{eq:v_norm}. 

\citet{Gordon03} list \LmcNGzero\ LMC and \LmctwoNGzero\ LMC2 sightlines. 
We digitised all of them, but the digitised curve of Sk~$-$69~206 is offset from the \citetalias{FM90} fit of \citet{Gordon03} by \SkTwozerosixOffset\ in $A(x)/A(V)$, so we do not use it, leaving \LmcNCal\ LMC sightlines. 
In the LMC2 sample, the sightline towards Sk~$-$69~256 has an extremely low $R(V)$ of 0.64, which \citet{Gordon03} attribute to poor JHK photometry, contamination by nearby hot dust, or a red companion, so this was excluded from the LMC2 average; we do the same, leaving us with \LmctwoNCal\ sightlines in the LMC2. 
The digitised points did not have any associated uncertainties, so all the fits to the LMC and LMC2 sightlines were unweighted. Because of this, the unweighted fits are dominated by the UV points since there are about 100 data points compared to only 6 optical-NIR points. 

The average LMC and LMC2 extinction curves are given in Table~4 of \citet{Gordon03}. In this table, the
uncertainty columns of these two curves are identical to each other and,
in \GzeroErrShiftMatch\ of \GzeroErrShiftRows\ rows, coincide with the
SMC Bar uncertainties offset by two rows. As we could not establish the
origin of this coincidence, we do not use these tabulated uncertainties.
Instead, we weight the LMC and LMC2 averages by uncertainties derived from the scatter of their sightlines: at each $x$, the standard deviation of the sightline values of $A(x)/A(V)$ divided by the square root of their number. 
This choice has the advantage of reflecting
the measured sightline-to-sightline variation within each sample.
We note one further discrepancy. The LMC $K$-band ($x = 0.455 \, \mu \mathrm{m}^{-1}$) and LMC2 $H$-band ($0.606 \, \mu \mathrm{m}^{-1}$) average extinctions are given as 0.030 and 0.097 respectively, but the same values in the \texttt{dust\_extinction} package \citep{Gordon24JOSS} are 0.100 and 0.150.
Taking the average of the digitised sightlines, the same values are \LmcKRecomputed~$\pm$~\LmcKRecomputedErr\ and \LmctwoHRecomputed~$\pm$~\LmctwoHRecomputedErr, which are consistent with the values given in the \texttt{dust\_extinction} package. 
Because of this minor issue, we plot these two points as published but leave them out of the full-curve reduced $\chi^2$ in Section~\ref{ssec:avg_curves}. 
With these points included, the best-fitting $R(V)$ of the LMC and LMC2 averages would be \LmcRvAvgPrintedTwosf\ and \LmctwoRvAvgPrintedTwosf.

The $R(V)$ values associated with the extinction curves and their sightlines were derived using NIR photometry, so we refer to them as photometric $R(V)$ henceforth. The photometric $R(V)$ values for the LMC and LMC2 extinction curves and their associated sightlines are from \citet{Gordon03} and for the SMC are from \citet{Gordon24}. 
\citet{Gordon03} derived the photometric $R(V)$ for the LMC and LMC2 extinctions by minimising the $\chi^2$ between the measured RIJHK band extinction and the \citet{RL85} curve.
For the SMC extinction curves, \citet{Gordon24} used the more recently published \citet{Decleir22} curve to calculate $A(V)$, which was then used to calculate $R(V)$.
Thus the $R(V)$ values of the SMC, and the LMC and LMC2 extinctions lie on different scales. 
With these data, we now describe the functional form that we calibrate on them. 

%---------------------------------------------------
\section{The Functional Form} \label{sec:CCM}
\citetalias{CCM89} derived their relation for Milky Way sightlines, using the UV extinction of 45 stars measured by \citet{FM86, FM88} together with optical and NIR photometry.
These curves are based on the empirical finding by \citet{Cardelli88} that $A(x)/A(V)$ is linear in $1/R(V)$ for all values of $x = 1/\lambda$ in units of $\mu \mathrm{m}^{-1}$. 
Thus, extinction at any wavelength can be written as 
\begin{equation}
    \label{eq:ccm}
    \frac{A(x)}{A(V)} = a(x) + \frac{b(x)}{R(V)}
\end{equation}
where $a(x)$ and $b(x)$ are piecewise functions in $x$. 
 These curves have since been validated across different sightlines within the Milky Way by \citet{Clayton00} and \citet{Valencic04} (but see \citealt{Fitzpatrick07}).
The study of \citet{Gordon23} derived a new $R(V)$-dependent relation from 912\,\AA\ to 32\,$\mu\mathrm{m}$. This relationship varies with $(1/R(V) -1/3.1)$, where 3.1 is the Milky Way average $R(V)$. The \citet{Gordon23} extinction curve captures detailed spectral features in the optical and IR segments of the curve, but building on it is beyond the scope of this work. For this reason, we choose the \citetalias{CCM89} curve as our starting point rather than the more recent \citet{Gordon23} extinction curve.    

A consequence of using only a single free parameter is that values of the extinction curve parameters, such as the UV slope, the UV bump strength, and the optical slope, cannot vary independently: all change together through $R(V)$. 
As a result, we have a parametric form which, once calibrated to a specific type of dust, varies systematically across all wavelengths. Therefore, the \citetalias{CCM89} extinction curve, having been calibrated to Milky Way-like dust, has limited use outside of the Milky Way \citep{Gordon03}. 
We refit the coefficients of the \citetalias{CCM89} curves so that they can reproduce the LMC, LMC2 and SMC extinction curves, but before refitting, we ask which parts of the \citetalias{CCM89} curve actually need to change.

\begin{figure}
    \centering
    \includegraphics[width=\columnwidth]{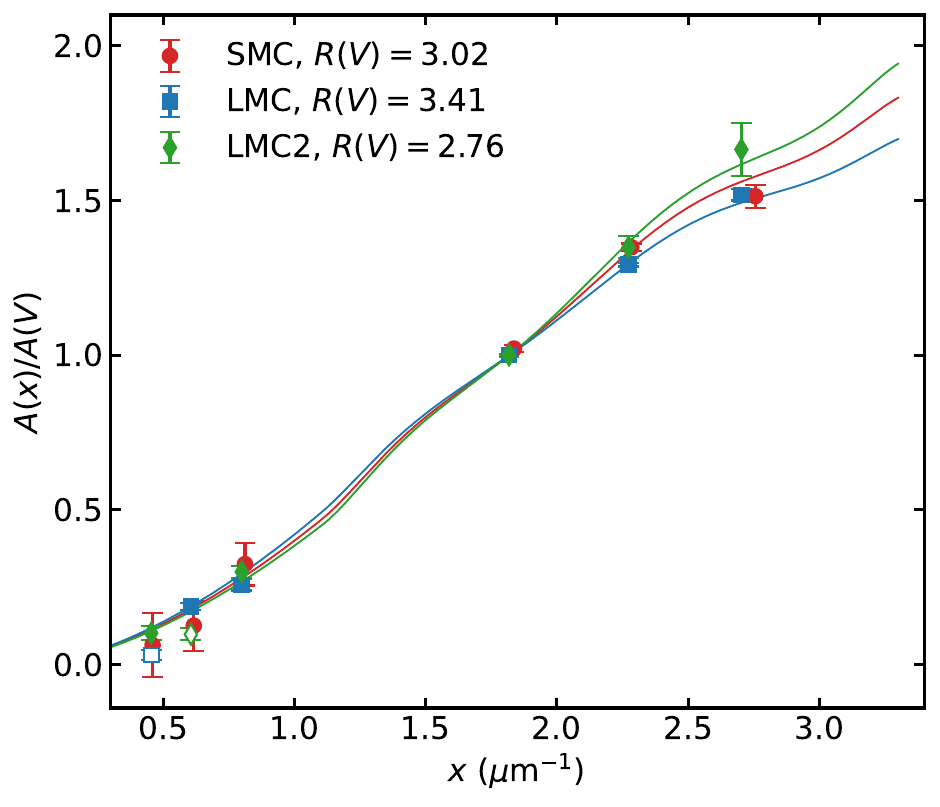}\par\nointerlineskip
    \caption{The optical and NIR data of the SMC (red circles), taken from \protect\citet{Gordon24}, and of the LMC (blue squares) and LMC2 (green diamonds), taken from \protect\citet{Gordon03}, compared with the
    \protect\citetalias{CCM89} curves at their nominal $R(V)$ values (lines). The open symbols are the LMC $K$-band and LMC2 $H$-band points, which are not used in calculating the reduced $\chi^2$. The LMC and LMC2 uncertainties are derived from the scatter of their sightlines, as described in the text.}
    \label{fig:ccm_nir}
\end{figure}

The NIR section of the \citetalias{CCM89} curve ($0.3 \, \mu \mathrm{m}^{-1} \leq x < 1.1 \, \mu \mathrm{m}^{-1}$) is a power law, as given below: 
\begin{equation}
\label{eq:ccm_nir_a}
    a(x) = 0.574 \,  x^{1.61}
\end{equation}
\begin{equation}
\label{eq:ccm_nir_b}
    b(x) = -0.527 \, x^{1.61}
\end{equation}
followed by a seventh-order polynomial for the optical part ($1.1 \, \mu \mathrm{m}^{-1} \leq x \leq 3.3 \, \mu \mathrm{m}^{-1}$):
\begin{multline}
    \label{eq:ccm_opt_a}
   a(x) = 1 + 0.17699 \, y -0.50447y^2 - 0.02427y^3 \\
   + 0.72085y^4 + 0.01979y^5 - 0.77530y^6 + 0.32999y^7
\end{multline}
\begin{multline}
\label{eq:ccm_opt_b}
    b(x) = 1.41338y + 2.28305y^2 + 1.07233y^3 \\
    - 5.38434y^4 - 0.62251y^5 + 5.30260y^6 -2.09002y^7
\end{multline}
where $y = (x-1.82)$. 
We tested these sections against the optical and NIR data of the three average curves at their nominal $R(V)$ and obtained a reduced $\chi^2$ of \SmcCcmOptnirChi\ for the SMC, \LmcCcmOptnirChi\ for the LMC and \LmctwoCcmOptnirChi\ for the LMC2, leaving out the LMC $K$-band and LMC2 $H$-band points discussed in Section~\ref{sec:data}. 
With these points included, the LMC and LMC2 reduced $\chi^2$ values are \LmcCcmOptnirChiPrinted\ and \LmctwoCcmOptnirChiPrinted, respectively. 
These two points are the ones whose published values disagree with the \texttt{dust\_extinction} values and with the mean of the digitised sightlines (Section~\ref{sec:data}), which is why we leave them out.
The optical-NIR segments of the average extinction and the \citetalias{CCM89} curves at their $R(V)$ are shown in Figure~\ref{fig:ccm_nir}. 
The \citetalias{CCM89} optical and NIR curves therefore describe all three average extinctions at their nominal $R(V)$s, so we keep them unchanged.  

The discrepancies between the \citetalias{CCM89} Milky Way and the Magellanic Cloud extinction curves lie almost entirely in the UV segment of the curve \citep{Gordon03}. The UV segment of the curve ($x > 3.3 \, \mu \mathrm{m}^{-1}$) consists of a term to describe the UV intercept, one for the near-UV slope, a Lorentzian-like bump term, and a cubic polynomial for the far-UV rise, as given below: 

\begin{equation}
    \label{eq:ccm_a}
    a(x) = a_1 + a_2 \, x + \frac{a_3}{(x - 4.6)^2 + \gamma} + F_a(x)
\end{equation}

\begin{equation}
\label{eq:ccm_fa}
F_a(x) = \begin{cases}
f_{a1} \, (x - 5.9)^2 + f_{a2} \, (x - 5.9)^3, & 5.9 \leq x \leq 8 \\
0, & x < 5.9
\end{cases}
\end{equation}

\begin{equation} 
    \label{eq:ccm_b}
b(x) = b_1 + b_2 \, x + \frac{b_3}{(x - 4.6)^2 + \gamma} + F_b(x)
\end{equation}

\begin{equation}
\label{eq:ccm_fb}
F_b(x) = \begin{cases}
f_{b1} \, (x - 5.9)^2 + f_{b2} \, (x - 5.9)^3, & 5.9 \leq x \leq 8\\
0, & x < 5.9
\end{cases}
\end{equation}
We fit the UV segment to data with $3.3 < x \leq$ \XMax\ $\mu \mathrm{m}^{-1}$, so the equations are defined only up to this limit; at larger $x$, the curves are extrapolations (see Section~\ref{ssec:limitations}).

The only free elements of the functional form are therefore the UV coefficients of Equations~\ref{eq:ccm_a}, \ref{eq:ccm_fa}, \ref{eq:ccm_b}, and \ref{eq:ccm_fb}. Section~\ref{sec:method} describes how they were determined. 

%------------------------------------------------
\section{Fitting Method} \label{sec:method}

Before describing how the coefficients in equations~\ref{eq:ccm_a} to \ref{eq:ccm_fb}
were obtained for each curve, we mention the constraints we impose on them, since these constraints fix the number of free parameters. 
The first is continuity at the UV-optical breakpoint, $x = 3.3\,\mu\mathrm{m}^{-1}$. 
At this wavelength ($\lambda = 3030$ \AA) the \citetalias{CCM89} optical polynomials give $a(3.3) = 0.66208$ and $b(3.3) = 3.53402$, 
and the UV segment, equations~\ref{eq:ccm_a} and \ref{eq:ccm_b}, is required to reproduce both values. 
We enforce this constraint by eliminating $a_1$ and $b_1$ analytically. This fixes $a_1$ and $b_1$ once the other coefficients are chosen, so the values of $a_1$ and $b_1$ in Table~\ref{tab:pars} are derived quantities rather than free parameters. 
All coefficients in Table~\ref{tab:pars} are given to five significant figures, with which continuity holds to better than \ContTabMaxTex.

% Generated by revision/t8_tables.py from numbers.json -- do not edit.
\begin{table*}
\caption{Coefficients of the UV segment (equations~\ref{eq:ccm_a}--\ref{eq:ccm_fb}). $a_1$ and $b_1$ follow from continuity at
$x = 3.3\,\mu\mathrm{m}^{-1}$. The second row of each family gives the 16th--84th percentile range over 200 bootstrap resamples of the calibrating sightlines. For the SMC, $f_{a2}$ and $f_{b2}$ are set to 0. For the LMC and LMC2, $f_{a1} = f_{b1}$ and $f_{a2} = f_{b2}$.}
\label{tab:pars}
\centering
\begin{tabular}{lrrrrrr}
\toprule
Extinction & $a_1$ & $a_2$ & $a_3$ & $f_{a1}$ & $f_{a2}$ & \\
\midrule
SMC & 0.78789 & -0.036257 & -0.011264 & -0.089128 & 0 \\
\quad 16--84\% & [0.1085, 0.8431] & [-0.055, 0.1672] & [-0.01039, 0.01712] & [-0.09345, 0.2188] & [0, 0] \\
LMC & 2.7468 & -0.51496 & -0.79588 & 0.16752 & -0.057524 \\
\quad 16--84\% & [1.305, 4.33] & [-0.9991, -0.3367] & [-0.8111, 0.9278] & [0.09417, 0.1358] & [-0.0347, -0.01796] \\
LMC2 & 0.27302 & 0.094287 & 0.1456 & 0.13232 & -0.037427 \\
\quad 16--84\% & [-0.4849, 0.3844] & [0.06081, 0.3888] & [-0.2442, 0.2527] & [0.121, 0.1395] & [-0.04034, -0.03222] \\
\midrule
Extinction & $b_1$ & $b_2$ & $b_3$ & $f_{b1}$ & $f_{b2}$ & $\gamma$ \\
\midrule
SMC & -4.3313 & 2.3726 & 0.065313 & 0.48075 & 0 & 0.13793 \\
\quad 16--84\% & [-4.547, -2.333] & [1.776, 2.444] & [-0.03251, 0.06076] & [-0.4717, 0.4817] & [0, 0] & [0.07367, 0.123] \\
LMC & -7.8745 & 2.8705 & 3.9983 & 0.16752 & -0.057524 & 0.37536 \\
\quad 16--84\% & [-13.32, -3.057] & [2.285, 4.542] & [-1.972, 3.998] & [0.09417, 0.1358] & [-0.0347, -0.01796] & [0.3512, 0.4049] \\
LMC2 & 0.9201 & 0.81244 & -0.12546 & 0.13232 & -0.037427 & 0.17874 \\
\quad 16--84\% & [0.6574, 3.005] & [0.00217, 0.905] & [-0.4243, 0.9512] & [0.121, 0.1395] & [-0.04034, -0.03222] & [0.1699, 0.1792] \\
\bottomrule
\end{tabular}
\end{table*}

The second constraint concerns the 2175~\AA \, bump. 
We fix its centre at $x = 4.6\,\mu\mathrm{m}^{-1}$ and use a single width, $\gamma$, in both $a(x)$ and $b(x)$. 
This is a departure from \citetalias{CCM89}, who used different centres ($4.67$ and $4.62\,\mu\mathrm{m}^{-1}$) and widths ($\gamma = 0.341$ and $0.263$) in $a(x)$ and $b(x)$. 
We adopt the simpler form which has three fewer free coefficients. 
In the LMC and LMC2, the bump centres of the individual sightlines lie between 4.36 and 4.72 $\mu \mathrm{m}^{-1}$ \citep{Gordon03}, within about 5 per cent of the fixed value that we use in our fit, $4.6\,\mu\mathrm{m}^{-1}$. 
The bump is represented by a Lorentzian, unlike the Drude profile in the \citetalias{FM90} parameterisation.
The width parameter of the Lorentzian, $\gamma$, is related to its full width at half maximum (FWHM) as $2\sqrt{\gamma}$.
This value is \SmcFwhm~$\mu\mathrm{m}^{-1}$ for the SMC, \LmcFwhm~$\mu\mathrm{m}^{-1}$ for the LMC, and \LmctwoFwhm~$\mu\mathrm{m}^{-1}$ for the LMC2.

The third constraint concerns the far-UV terms.
For the LMC and LMC2, the same far-UV coefficients are used in $a(x)$ and $b(x)$, so that $F_a(x) = F_b(x)$. 
For the SMC we initially limit the cubic terms to $|f_{a2}|, \, |f_{b2}| \leq$~\SmcFatwoLimTex. With this constraint, the cubic terms obtained contribute at most $3 \times 10^{-4}$ to $A(x)/A(V)$. 
Modifying the functional form so that $f_{a2} = f_{b2} = 0$ does not change $\Delta_R$ and the $\chi^2$ to the average. 
Thus we adopt this form for the SMC. 
With these constraints, the UV segment has 7 free coefficients for the SMC, LMC and LMC2. 

Fits to the SMC sightlines are weighted by their uncertainties; fits to the digitised LMC and LMC2 sightlines are unweighted, since no uncertainties are available for them.
In all fits for $R(V)$, both here and in Section~\ref{sec:results_disc}, we allow $R(V)$ to vary between \RvLo\ and \RvHi, the same range for every sightline and every family, and identify any sightline whose fit reaches a bound. As a metric to judge how well each sightline recovers $R(V)$, we define the following quantity $\Delta_R$ as,
\begin{equation}
    \label{eq:dR}
    \Delta_R = \mathrm{median}_i \left| \frac{R_{\mathrm{fit},i}-R_{\mathrm{phot},i}}{R_{\mathrm{phot},i}} \right|.
\end{equation}

Since we use the \citetalias{CCM89} functional form as our basis, the most straightforward approach to obtaining the coefficients would be to use the same method as theirs.
We forgo this method in favour of a modified approach, but to explain the motivations behind this choice, we start by providing a brief explanation of the method used by \citetalias{CCM89}. 
The procedure starts by fitting a linear polynomial $a_i+b_i/R(V)$ between $A(x_i)/A(V)$ of the different sightlines and $1/R(V)$ for different values of $x_i$.
To the resulting $a_i$ and $b_i$ values, the $a(x)$ and $b(x)$ expressions are fitted to obtain the fit coefficients. 

\begin{figure*}
    \centering
    \includegraphics[width=\textwidth]{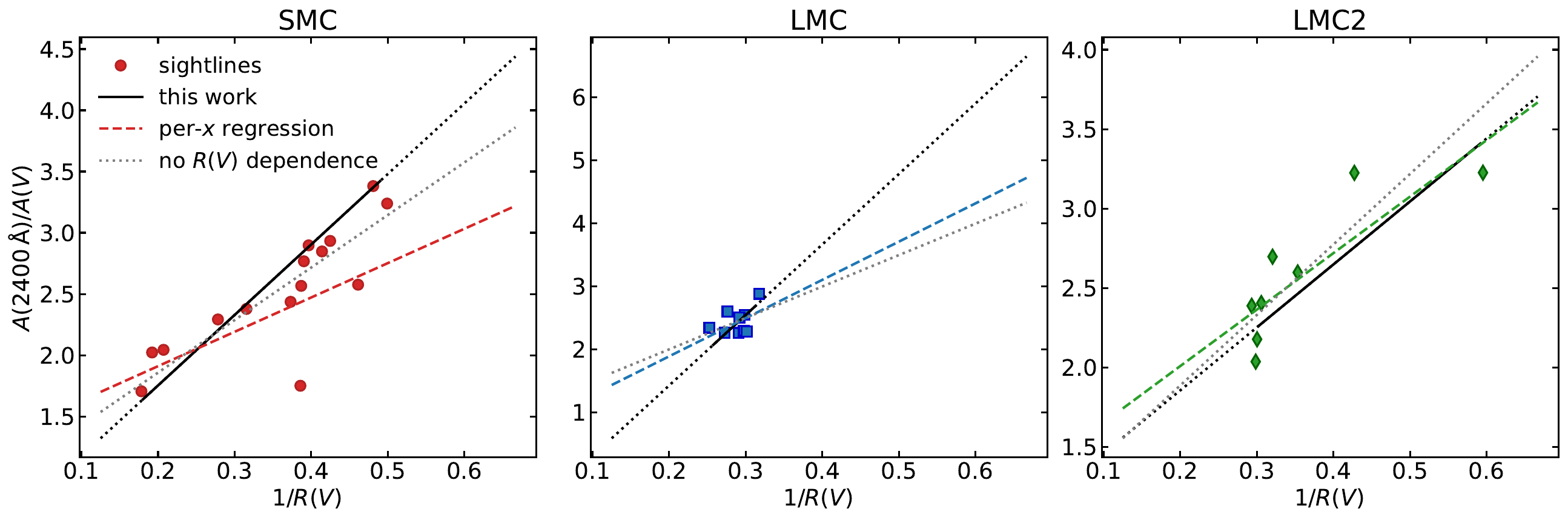} \par\nointerlineskip
    \caption{Extinction at 2400\,\AA\ versus $R(V)^{-1}$ for the calibrating sightlines of the SMC, LMC and LMC2. Solid lines: our curves over the $R(V)$ range of each sample (dotted: extrapolation). Dashed lines: the per-$x$ linear regression of the \protect\citetalias{CCM89} method (Section~\ref{sec:method}). Grey dotted lines: $A/A(V) = 1 + \bar{k}/R(V)$, where $\bar{k}$ is the mean $k(x)$ of the calibrating sightlines at this wavelength. This is the relation expected if the reddening curve did not depend on $R(V)$, and it accounts for \SmcFigThreeFvePct\ per cent, \LmcFigThreeFvePct\ per cent and \LmctwoFigThreeFvePct\ per cent of the variance of the points. The LMC points cluster in $1/R(V)$; the LMC2 and SMC points span a much wider range.}
    \label{fig:ccm_lmc_smc}
\end{figure*}

\begin{figure*}
    \centering
    \includegraphics[width=\textwidth]{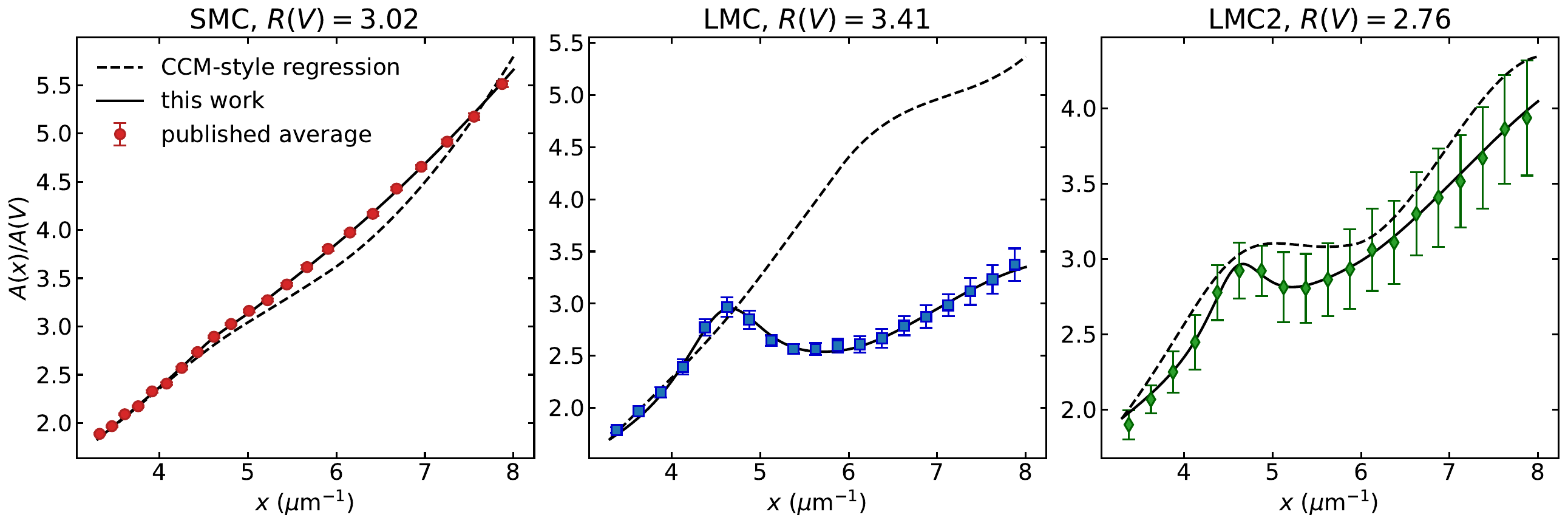} \par\nointerlineskip
    \caption{The published average curves (red circles for the SMC, blue squares for the LMC and green diamonds for the LMC2), the curves reconstructed from the \protect\citetalias{CCM89}-method regression coefficients (dashed) and our adopted curves (solid). The \protect\citetalias{CCM89} regression curves deviate from the average extinction for all three curves. In the SMC, the deviation from the average is minor, but because of the small associated uncertainties, the deviations look large. In the LMC2, the \protect\citetalias{CCM89} regression curve lies above the average extinction curve and for the LMC, the \protect\citetalias{CCM89} curve increasingly deviates from the average curve with increasing $x$.}
    \label{fig:xmc_v_ccm_xmc}
\end{figure*}

This method fails, primarily for the LMC and LMC2, for two reasons. 
Since this method starts with a linear regression along the sightline extinctions, we need a sample size large enough and with a sufficiently wide sweep in $R(V)$ for the linear fit to be meaningful; in the LMC and LMC2, with 9 and 8 sightlines respectively, this is not the case. 
Furthermore, the LMC sightlines have a short $R(V)$ span of 3.15--3.96, a range that is only about \LmcRvSpanOverSig\ times the typical uncertainty of an individual photometric $R(V)$ value, so the slope of the regression is essentially unconstrained. 
Figure~\ref{fig:ccm_lmc_smc} illustrates this at a representative wavelength of 2400\,\AA: the LMC points are clustered in $1/R(V)$, whereas the SMC points span a much wider range. 
The LMC2 sample covers a wider range, but its slope is largely set by a single sightline, Sk~$-$69~265, at $1/R(V) \approx 0.6$. 
Figure~\ref{fig:xmc_v_ccm_xmc} compares the curves reconstructed from the regression coefficients with the published averages.
For the LMC, the reconstructed curve rises monotonically with $x$ and has no bump. 
For the LMC2, the diversity of shapes in the sightlines results in a curve that lies above the average at the nominal $R(V)$ of 2.76 and has a wider UV bump.

In the SMC, where the sample is larger and spans $R(V) = 2$--5.6, we find that the curve reconstructed from the $a_i$ and $b_i$ at $R(V) = 3.02$ follows the shape of the average, but because the extinction is measured very precisely, the remaining differences are large compared with its uncertainties. 
Consequently, the reduced $\chi^2$ to the UV average is \SmcCcmregChi, against \SmcChiAvgUvTwosf\ for the modified method discussed below. 
We also find that this curve recovers the photometric $R(V)$ of the sightlines less well, with $\Delta_R$  
of \SmcCcmregDRTwosf\ per cent in-sample and \SmcCcmregLooDR\ per cent in leave-one-out tests, against \SmcDR\ per cent and \SmcLooDR\ per cent obtained using the modified method. 
Since the functional forms provided in this work are intended to be a flexible form of the published averages, we opt to use the modified method for the SMC extinction as well.

Our modified method uses a two-step procedure which helps us mitigate the main issues highlighted above, i.e., the small sample size and the narrow $R(V)$ range. 
We first fit equations~\ref{eq:ccm}, \ref{eq:ccm_a} and \ref{eq:ccm_b} directly to the UV part of each average curve at its nominal $R(V)$ value (3.02 for the SMC, 3.41 for the LMC and 2.76 for the LMC2), subject to the constraints above, and record the minimum reduced $\chi^2$: $\chi^2_{\min}$.
A fit to a single curve at a single $R(V)$, however, constrains only the combination $a(x) + b(x)/R(V)$ at that $R(V)$ and not $a(x)$ and $b(x)$ separately: it fixes the shape of the curve at the nominal $R(V)$, but not how the curve changes with $R(V)$. 
To set that dependence, we fit the UV extinction of each calibrating sightline with $R(V)$ free for a trial set of coefficients and compute $\Delta_R$.
Because the model is linear in $1/R(V)$, this is solved in closed form. 
Among all the solutions with a reduced $\chi^2$ within \ChiTolPct\ per cent of $\chi^2_{\min}$, we select the set of coefficients that minimises $\Delta_R$. We also require the bump term $a_3 + b_3/R(V)$ to be non-negative over the $R(V)$ range of each calibrating sample because a negative bump amplitude is nonphysical.

For both steps, the bounded space of possible solutions consists of many local optima.
Therefore, we use a population-based global optimiser, \texttt{scipy.optimize.differential\_evolution}, which implements the differential evolution algorithm \citep{Storn97}. 
The algorithm starts with a population of trial coefficients drawn randomly within the bounds, creates a new trial set by combining members of the existing set and retains the one which improves the objective. 
The objective of the first step is to obtain coefficients which minimise the reduced $\chi^2$ to the average curve and the second step is to obtain coefficients which minimise $\Delta_R$ while maintaining the reduced $\chi^2$ to within \ChiTolPct\ per cent of $\chi^2_{\text{min}}$.

Because this algorithm is stochastic, its output depends on the initial state of a random number generator, the random seed. 
For reproducibility, we use \NSeeds\ fixed random seeds. In the first step, we adopt the best reduced $\chi^2$ over all the seeds as $\chi^2_{\text{min}}$. 
In the second step, we adopt the seed with the lowest $\Delta_R$, taking the lowest-numbered seed among those within \SeedTiePp\ percentage points of it.

The coefficients of all three families are bounded by the same box (Table~\ref{tab:bounds}), and their uncertainties are estimated using \NBoot\ bootstrap resamples of the calibrating sightlines, with step~2 repeated for each. 
In the LMC, because of the narrow span in $R(V)$, only the combination of $a_3 + b_3/R(V)$ is constrained. Within the bounds, the values of $a_3$ and $b_3$ trade off such that the resulting $\Delta_R$ hardly changes (between \LmcDRSeedLo\ per cent and \LmcDRSeedHi\ per cent over the seeds), and the adopted $b_3$ lies at its upper bound. As a result, the LMC curve outside its calibrated range is undetermined.

The resulting coefficients are given to five significant figures in Table~\ref{tab:pars}.  
In Section~\ref{sec:results_disc} we ask three questions about these: does each curve reproduce the average from which it was built; does it predict the extinction of individual sightlines at their independently measured photometric $R(V)$; and how much of the $R(V)$ information comes from the UV, the only part of the curve that we refit?

\section{Results and Discussion} \label{sec:results_disc}
\begin{figure*}
    \centering
    \includegraphics[width=\textwidth]{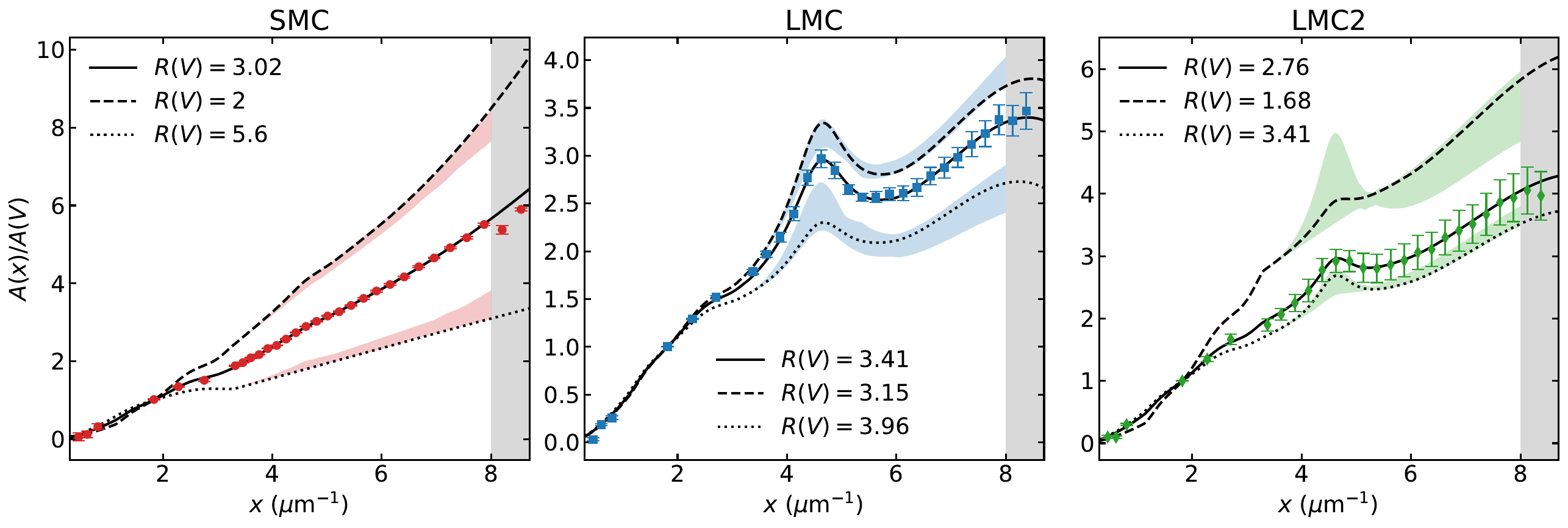} \par\nointerlineskip
    \caption{The SMC, LMC and LMC2 functional forms (solid lines) reproduce the average extinction at the nominal $R(V)$ of the published averages: 3.02, 3.41 and 2.76. The dashed and dotted lines show each prescription at the lower and upper ends of the $R(V)$ range of its calibrating sample: 2.0--5.6 for the SMC, 3.15--3.96 for the LMC and 1.68--3.41 for the LMC2; the points with the error bars are the published averages. The coloured region surrounding the upper and lower curves represents the bootstrap 16th--84th percentile ranges of the curves. The grey region $x > 8 \, \mu \mathrm{m}^{-1}$ is beyond the calibrated range. The curves are continuous at $x = 3.3 \, \mu \mathrm{m}^{-1}$ by construction.}
    \label{fig:results}
\end{figure*}
% Generated by revision/t8_tables.py from numbers.json -- do not edit.
\begin{table*}
\centering
\caption{Reproduction of the published average curves at the nominal $R(V)$. Reduced $\chi^2$ with the degrees of freedom
in brackets (dof $= N - 1$, not counting the seven UV coefficients fitted to the same points): full curve ($x \le 8\,\mu\mathrm{m}^{-1}$; the LMC $K$ and LMC2 $H$ points are excluded, see
Section~\ref{sec:data}) and UV only ($3.3 < x \le 8$). The SMC average is weighted by the \protect\citet{Gordon24} uncertainties, the LMC and LMC2 averages by uncertainties from the scatter of their sightlines. The last two columns give the
point that dominates the full-curve $\chi^2$ and its share (\%).}
\label{tab:avg}
\begin{tabular}{lrrrrrr}
\toprule
Extinction & Nominal $R(V)$ & Best-fit $R(V)$ & $\chi^2_{\text{all}}$ (dof) & $\chi^2_{\text{UV}}$ (dof) & $x_{\max\chi^2}$ & Share \\
\midrule
SMC & 3.02 & 3.015 $\pm$ 0.004 & 1.795 (27) & 2.062 (21) & 3.323 & 30 \\
LMC & 3.41 & 3.395 $\pm$ 0.016 & 0.684 (23) & 0.514 (18) & 0.800 & 25 \\
LMC2 & 2.76 & 2.814 $\pm$ 0.069 & 0.200 (23) & 0.058 (18) & 0.800 & 62 \\
\bottomrule
\end{tabular}
\end{table*}

\subsection{Reproduction of the average curves} \label{ssec:avg_curves}
The basic check of a working model is self-consistency, which we quantify using two tests. 
First, we fit each curve to its average extinction to check how the recovered $R(V)$ value compares to the nominal one.  

When fitted to the full average curves ($x \leq$~\XMax~$\mu \mathrm{m}^{-1}$) with $R(V)$ free, the three functional forms return $R(V) = $~\SmcRvAvg~$\pm$~\SmcRvAvgErr\ (SMC), \LmcRvAvg~$\pm$~\LmcRvAvgErr\ (LMC) and \LmctwoRvAvg~$\pm$~\LmctwoRvAvgErr\ (LMC2), which lie within \SmcRvAvgDev, \LmcRvAvgDev\ and \LmctwoRvAvgDevTwosf\ per cent of their nominal values.

Next we check the goodness of fit of the functional forms at the nominal $R(V)$ to the average extinction curves. 
At their nominal $R(V)$ values, the reduced $\chi^2$ to the full curves is \SmcChiAvgFullTwosf\ for the SMC, \LmcChiAvgFullTwosf\ for the LMC and \LmctwoChiAvgFullTwosf\ for the LMC2. 
When fitted only to the UV part, we obtain a reduced $\chi^2$ of \SmcChiAvgUvTwosf, \LmcChiAvgUvTwosf\ and \LmctwoChiAvgUvTwodp\ for the SMC, LMC and LMC2 respectively. 
In the LMC and LMC2, these values are below 1 because the uncertainties derived from the sightline scatter are larger than the measurement errors of the averages. 
Note that the above values for the LMC and LMC2 are calculated ignoring the published LMC $K$-band and LMC2 $H$-band points. When we include those, $\chi^2$ becomes \LmcChiAvgPrinted\ and \LmctwoChiAvgPrinted\ for the LMC and LMC2, respectively. 
The results of both tests are summarised in Table~\ref{tab:avg}.

Having established that the functional forms reproduce the average extinction curves well, we now consider how well the curves can reproduce the sightlines belonging to their respective families.

\subsection{Prediction of sightlines at photometric $R(V)$} \label{ssec:prediction}

The fit coefficients for the functional forms were derived on the condition of minimising $\Delta_R$ for each family of curves. 
Fitting the extinction curves back to the sightlines would therefore not serve as an independent test of the functional forms. Instead, we test how well the extinction curves can reproduce the sightlines at their photometric $R(V)$.   

Since the LMC and LMC2 sightline data do not have associated uncertainties, we report the root mean square (RMS) of the residuals as a measure of goodness of fit and use the \citetalias{CCM89} Milky Way curve as a benchmark, since it is the single-parameter fit that would otherwise be used. A comparison between our fit and the Milky Way curves shows the improvement in fit obtained by refitting the UV segment to Magellanic dust.  
The median RMS residual for the LMC sightlines is \LmcMedRmsRphot\ compared to \LmcCcmStat\ obtained using the Milky Way curve. 
For the LMC2 sightlines, the median RMS residual is \LmctwoMedRmsRphot\ compared to the Milky Way RMS residual of \LmctwoCcmStat.
The LMC2 residuals are larger than those of the LMC because of the diversity of shapes among the LMC2 sightlines: their UV bump widths vary between 0.54 and 1.9~$\mu \mathrm{m}^{-1}$ and their far-UV rise between $-0.3$ and 0.4 (the \citetalias{FM90} $\gamma$ and $c_4$ coefficients given in \citealt{Gordon03}).

When evaluated at the photometric $R(V)$ values for each sightline, the SMC functional form reproduces the UV extinction of the \SmcNCal\ calibrating sightlines with a median reduced $\chi^2$ of \SmcMedChiRphot, with \SmcNChiLtTwo\ of them below 2. 
The \citetalias{CCM89} Milky Way curve gives a median reduced $\chi^2$ of \SmcCcmStat\ on the same data. 
These reduced $\chi^2$ values are computed using the measurement uncertainties only, so values above 1 reflect sightline-to-sightline differences that a one-parameter curve cannot describe. 

The SMC functional form does not work for two sightlines. 
The first sightline, AzV~214, has a reduced $\chi^2$ of \AzvtwoonefourChi\ at its photometric $R(V)$ of \AzvtwoonefourRvPub~$\pm$~\AzvtwoonefourRvErr\ and its best-fit $R(V)$ is \AzvtwoonefourRvFit.
UV extinction along this sightline lies far below the linear $1/R(V)$ relationship; therefore, the functional form overestimates the UV extinction at its photometric $R(V)$.  
The second sightline, SMC~5-398, has a reduced $\chi^2$ of \SmcfivethreenineeightChi\ at its photometric $R(V)$, but its residuals decrease linearly with $x$, indicating that the variation of the data from the functional form is systematic rather than random. 
Two further sightlines, 2dFS~413 and SMC~5-3739, are poorly reproduced at their photometric $R(V)$ (reduced $\chi^2$ of 5.5 and 10.0) but well at their best-fitting $R(V)$ (0.52 and 0.86). Their UV shapes are SMC-like, but their photometric $R(V)$ values lie 31 and 21 per cent from the calibration. AzV~214, by contrast, is poorly fitted even at its best-fitting $R(V)$ (10.9).  

% Generated by revision/t8_tables.py from numbers.json -- do not edit.
\begin{table*}
\caption{How much $R(V)$ information the calibration uses. $\Delta_R$ (\%) of the UV fits in $A(x)/A(V)$ / in
$k(x)$: this work, in-sample and leave-one-out; the null model (Section~\ref{ssec:rv_source}: the mean reddening
curve of the other sightlines; in $k(x)$ it carries no $R(V)$, so the median photometric $R(V)$ of the other
sightlines is used); the CCM Milky Way curve; and the median over $N = 200$ recalibrations with the
photometric $R(V)$ permuted. $p = (1 + n)/(N + 1)$, where $n$ is the number of permutations with $\Delta_R$ at or below
the real value ($n$ = 26 / 33, 87 / 95, 47 / 109 for the SMC, LMC and LMC2). Last column: median $\chi^2$ (SMC) or RMS (LMC, LMC2)
at the photometric $R(V)$, this work / CCM.}
\label{tab:null}
\centering
\begin{tabular}{lrrrrrrr}
\toprule
Family & This work & Leave-one-out & Null & CCM MW & Permutation & $p$ & Fit at $R_{\rm phot}$ \\
\midrule
SMC & 3.7 / 23.2 & 4.8 / 25.2 & 7.2 / 18.8 & 10.1 / 43.0 & 5.6 / 33.4 & 0.134 / 0.169 & 1.91 / 11.39 \\
LMC & 3.4 / 6.9 & 4.5 / 8.0 & 9.1 / 3.5 & 12.4 / 29.4 & 3.7 / 7.1 & 0.438 / 0.478 & 0.19 / 0.39 \\
LMC2 & 2.8 / 21.6 & 4.2 / 31.2 & 8.2 / 7.7 & 11.2 / 30.4 & 3.0 / 20.6 & 0.239 / 0.547 & 0.22 / 0.48 \\
\bottomrule
\end{tabular}
\end{table*}

\begin{figure*}
    \centering
    \includegraphics[width=\textwidth]{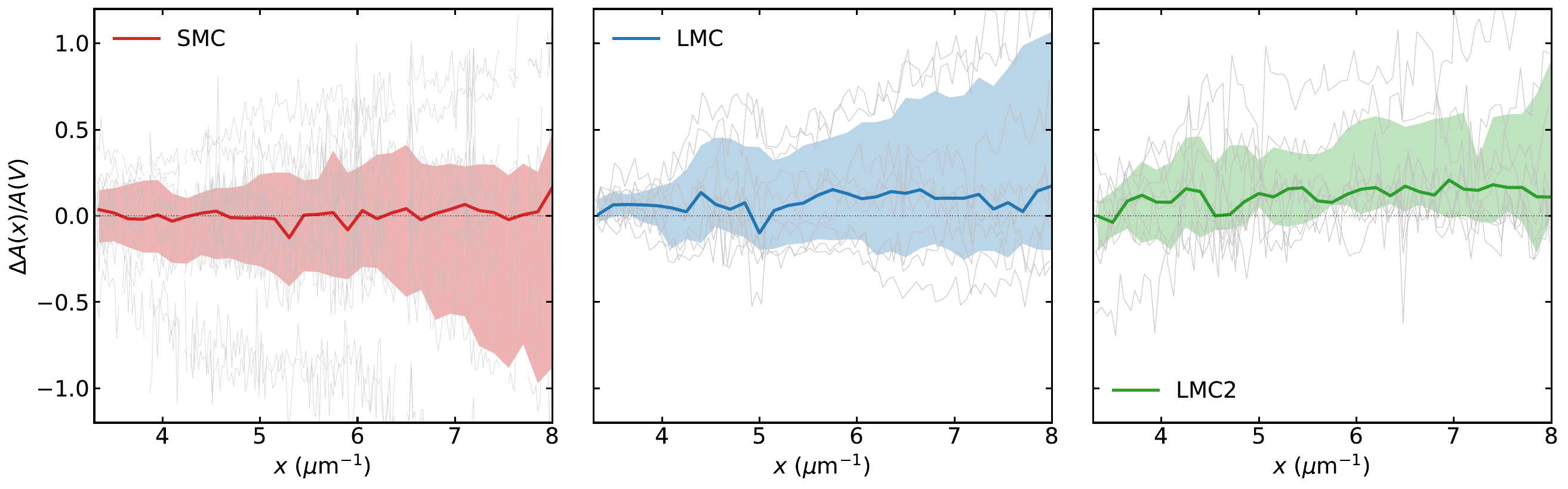} \par\nointerlineskip
    \caption{Residuals of the calibrating sightlines from the SMC, LMC and LMC2 curves at their photometric $R(V)$ (grey). The red, blue and green lines denote the median residuals of the SMC, LMC and LMC2 sightlines, respectively, and the shaded region surrounding the line represents the 16th--84th percentile range across the sightlines in bins of $0.15 \, \mu \mathrm{m}^{-1}$. The median residual of the SMC extinction is roughly symmetric about zero. The median residual of the LMC2 extinction curve exhibits a positive offset which is a consequence of the modified fitting method we used.}
    \label{fig:residual}
\end{figure*}

\subsection{Leave-one-out analysis} \label{ssec:loo}

Since the coefficients in Table~\ref{tab:pars} were derived by calibrating and testing them on the same set of sightlines, we test how sensitive the goodness of fit and the agreement between the best-fit and photometric $R(V)$ are to the calibrating sample. For this, we perform a leave-one-out analysis where we exclude each sightline, obtain the coefficients using the remaining sightlines and test how well the functional form predicts the $R(V)$ of the omitted sightline. 

The out-of-sample $\Delta_R$ rises from \SmcDR\ per cent to \SmcLooDR\ per cent in the SMC, from \LmcDR\ per cent to \LmcLooDR\ per cent in the LMC and from \LmctwoDR\ per cent to \LmctwoLooDR\ per cent in the LMC2. 
The out-of-sample median reduced $\chi^2$ at the photometric $R(V)$ in the SMC is \SmcLooStat\ compared to \SmcMedChiRphot\ in-sample, and the median RMS of the LMC and LMC2 sightlines is \LmcLooStat\ and \LmctwoLooStat\ compared to \LmcMedRmsRphot\ and \LmctwoMedRmsRphot\ in-sample. Table~\ref{tab:null} collects these statistics for all three families.
This shows that $R(V)$ recovery is the more sample-dependent statistic. 

\subsection{Residuals} \label{ssec:residuals}

Figure \ref{fig:residual} shows the residuals from the model evaluated at the photometric $R(V)$ values as a function of $x$. 
The median residual of each family of curves is shown using the thick line, with the shaded region representing the 16th--84th percentile range around the median. 

The median residual lies between \SmcResidMedMin\ and \SmcResidMedMax\ for the SMC, between \LmcResidMedMin\ and \LmcResidMedMax\ for the LMC and between \LmctwoResidMedMin\ and \LmctwoResidMedMax\ for the LMC2. 
In the LMC2, the median residual has a positive offset, where \LmctwoNBelowAuv\ of the \LmctwoNCal\ sightlines have a best-fitting $R(V)$ below the photometric value (median offset \LmctwoMedSignedDevAuv\ per cent). 
This is a consequence of the method of fitting used. 
The LMC2 extinction curve obtained using the least-squares fit along the sightlines requires a higher average $R(V)$ value of about 3 to recover the average extinction curve (see the right-hand panel of Figure \ref{fig:xmc_v_ccm_xmc}).
By forcing a fit to the average extinction curve at the nominal $R(V)$ of 2.76, we introduce a bias in the recovered $R(V)$ values. 
Lower $R(V)$ values correspond to higher UV extinction relative to $A(V)$, resulting in the observed positive offset in the median residuals. 

The influence of the UV extinction on the $R(V)$ naturally leads to the question of how much of the $R(V)$ information is contained within the UV extinction, which we discuss in the following section. 

\subsection{Where does the $R(V)$ information come from?} \label{ssec:rv_source}

When discussing how much information about the $R(V)$ is present in the UV extinction, it is important to distinguish between the UV extinction and the UV section of the functional form. 
This is because our functional forms are designed so that extinction at every wavelength is related to $R(V)$: the condition of linearity imposed on $A(x)/A(V)$ and $1/R(V)$ by Equation~\ref{eq:ccm} ensures this. 
Furthermore, the UV section of our functional forms is calibrated so that fits to their sightlines return the photometric $R(V)$ as accurately as possible.
Thus, by design, the UV section of all three functional forms is related to $R(V)$.
However, whether the UV extinction itself carries $R(V)$ information cannot be answered using this, since each sightline is converted to $A(x)/A(V)$ using its own photometric $R(V)$ in Equation~\ref{eq:v_norm} \citep[cf.][]{Fitzpatrick07}.
To check whether the $R(V)$ dependence is present in the UV extinction, we ran three tests which are described in detail in Appendix~\ref{app:B} and summarised below. 

\textbf{Fits to the reddening curve $k(x)$:} If the UV extinction bears any $R(V)$ dependence, $R(V)$ recovery when fitting in $k(x)$ should be comparable to the same in $A(x)/A(V)$. Fitting the UV segment alone recovers $R(V)$ with $\Delta_R$ of \SmcDRK\ per cent for the SMC, \LmcDRK\ per cent for the LMC and \LmctwoDRK\ per cent for the LMC2. The optical-NIR segment does better in the LMC and LMC2 (\LmcDRKOptnir\ and \LmctwoDRKOptnir\ per cent) but not in the SMC (\SmcDRKOptnir\ per cent), whose NIR photometry is largely removed by the quality cut.

\textbf{Null-model:} We assign a null model to each sightline which is obtained by taking the mean reddening curve of the others. These curves carry no intrinsic $R(V)$ information and thus should perform significantly worse than fits to the true sightline extinction if the UV extinction bears any $R(V)$ information. We find that fits to the null model do as well as or better than fits to the sightline extinction: \SmcNullDRK\ per cent for the SMC, \LmcNullDRK\ per cent for the LMC and \LmctwoNullDRK\ per cent for the LMC2. 

\textbf{Permutation test:} We recalibrate the functional form \NPerm\ times by recalculating $A(x)/A(V)$ with the photometric $R(V)$ randomly permuted among sightlines in each family. This gives median $\Delta_R$ of \SmcPermDR\ per cent for the SMC, \LmcPermDR\ per cent for the LMC and \LmctwoPermDR\ per cent for the LMC2, against \SmcDR, \LmcDR\ and \LmctwoDR\ per cent for the true assignment ($p =$ \SmcPermPTwosf, \LmcPermPTwosf\ and \LmctwoPermPTwosf). 

The results of these tests are given in Table~\ref{tab:null}. None of the three tests detects $R(V)$ information in the UV extinction beyond that introduced by Equation~\ref{eq:v_norm} and the calibration; with \LmctwoNCal--\SmcNCal\ sightlines per family they cannot exclude a weak dependence. In $A(x)/A(V)$ the UV fits recover $R(V)$ well because the UV coefficients were chosen to do so. In $k(x)$, the $R(V)$ information we find lies in the optical and NIR, where $R(V)$ is measured, and only where NIR photometry is available. \citet{Fitzpatrick07} noted that the normalisation by $A(V)$ can likewise exaggerate the apparent $R(V)$ dependence of Milky Way UV extinction.

% Generated by revision/t8_tables.py from numbers.json -- do not edit.
\begin{table*}
\centering
\rotatebox{90}{\begin{minipage}{0.97\textheight}
\caption{Best-fit $R(V)$ for each calibrating sightline. $A/A(V)$: fit to $A(x)/A(V)$ in the UV ($3.3 < x \le 8$). $k$: fit to $k(x)$ in the UV, and in the optical and NIR ($x \le 3.3$). $\Delta$ is the
percentage difference from the photometric value and $z = (R_k - R_{\rm phot})/\sigma_{\rm phot}$. CCM: Milky Way curve
fitted to $A(x)/A(V)$ in the UV. $\chi^2$ (SMC, weighted by the measurement uncertainties) and RMS (LMC, LMC2, unweighted) of
the UV residuals at the photometric and at the best-fit $R(V)$. Uncertainties are statistical only.}
\label{tab:sightlines}
\centering
\begin{tabular*}{\linewidth}{@{\extracolsep{\fill}}llrrrrrrrrrrrr}
\toprule
Family & Sightline & $R_{\rm phot}$ & $R_{A/A(V)}$ & $\Delta$ (\%) & $R_k$ & $\Delta_k$ (\%) & $z_k$ & $R_{k,\rm opt}$ &
CCM $R$ & $\chi^2_{\rm fixed}$ & $\chi^2_{\rm fit}$ & RMS$_{\rm fixed}$ & RMS$_{\rm fit}$ \\
\midrule
SMC & 2dFS~413 & 2.17 $\pm$ 0.54 & 2.84 & +31.0 & 5.85 $\pm$ 0.06 & +169.7 & +6.8 & 3.96 & 2.60 & 5.50 & 0.52 & \ldots & \ldots \\
SMC & 2dFS~626 & 2.35 $\pm$ 0.37 & 2.34 & -0.5 & 2.16 $\pm$ 0.06 & -8.3 & -0.5 & 1.24 & 2.16 & 0.69 & 0.69 & \ldots & \ldots \\
SMC & 2dFS~662 & 2.56 $\pm$ 0.34 & 2.52 & -1.6 & 2.43 $\pm$ 0.05 & -5.3 & -0.4 & 2.47 & 2.35 & 0.38 & 0.35 & \ldots & \ldots \\
SMC & 2dFS~699 & 2.52 $\pm$ 0.42 & 2.43 & -3.7 & 2.01 $\pm$ 0.07 & -20.3 & -1.2 & 2.36 & 2.27 & 0.25 & 0.16 & \ldots & \ldots \\
SMC & 2dFS~3014 & 2.68 $\pm$ 0.37 & 3.03 & +13.2 & 4.52 $\pm$ 0.05 & +68.6 & +5.0 & 5.05 & 2.74 & 2.84 & 0.84 & \ldots & \ldots \\
SMC & 2dFS~3171 & 2.42 $\pm$ 0.16 & 2.51 & +3.7 & 2.98 $\pm$ 0.03 & +23.2 & +3.4 & 2.39 & 2.32 & 1.14 & 0.51 & \ldots & \ldots \\
SMC & AzV~18$^{a}$ & 2.58 $\pm$ 0.37 & 2.81 & +8.6 & 3.91 $\pm$ 0.04 & +51.2 & +3.6 & 8.00 & 2.55 & 3.06 & 1.84 & \ldots & \ldots \\
SMC & AzV~214 & 2.59 $\pm$ 0.25 & 3.97 & +53.2 & 7.87 $\pm$ 0.02 & +203.6 & +21.3 & 2.41 & 3.52 & 81.65 & 10.87 & \ldots & \ldots \\
SMC & AzV~218$^{a}$ & 4.83 $\pm$ 0.80 & 3.79 & -21.4 & 1.00 $\pm$ 0.08 & -79.3 & -4.8 & 2.90 & 3.33 & 3.63 & 0.29 & \ldots & \ldots \\
SMC & AzV~23 & 3.17 $\pm$ 0.21 & 3.16 & -0.4 & 3.20 $\pm$ 0.02 & +0.8 & +0.1 & 3.56 & 2.84 & 0.57 & 0.56 & \ldots & \ldots \\
SMC & AzV~398 & 3.59 $\pm$ 0.21 & 3.39 & -5.7 & 2.69 $\pm$ 0.03 & -25.3 & -4.2 & 3.62 & 3.00 & 4.43 & 2.64 & \ldots & \ldots \\
SMC & BBB-SMC~280 & 5.61 $\pm$ 0.74 & 5.53 & -1.5 & 5.20 $\pm$ 0.05 & -7.4 & -0.6 & 5.74 & 4.39 & 1.91 & 1.88 & \ldots & \ldots \\
SMC & SMC~5-398$^{a}$ & 2.08 $\pm$ 0.49 & 2.16 & +3.7 & 2.33 $\pm$ 0.06 & +12.0 & +0.5 & 1.00 & 1.97 & 1.23 & 1.10 & \ldots & \ldots \\
SMC & SMC~5-3739 & 5.20 $\pm$ 0.66 & 4.11 & -21.1 & 1.09 $\pm$ 0.05 & -79.1 & -6.3 & 2.61 & 3.51 & 9.97 & 0.86 & \ldots & \ldots \\
SMC & SMC~5-79264 & 2.00 $\pm$ 0.24 & 2.05 & +2.4 & 2.41 $\pm$ 0.04 & +20.4 & +1.7 & 1.25 & 1.97 & 0.61 & 0.52 & \ldots & \ldots \\
LMC & Sk~$-$66~19 & 3.44 $\pm$ 0.21 & 3.56 & +3.4 & 3.66 $\pm$ 0.02 & +6.4 & +1.1 & 3.50 & 3.23 & \ldots & \ldots & 0.146 & 0.085 \\
LMC & Sk~$-$66~88 & 3.67 $\pm$ 0.19 & 3.54 & -3.4 & 3.44 $\pm$ 0.02 & -6.2 & -1.2 & 3.76 & 3.22 & \ldots & \ldots & 0.139 & 0.072 \\
LMC & Sk~$-$67~2 & 3.62 $\pm$ 0.35 & 3.03 & -16.4 & 2.38 $\pm$ 0.06 & -34.4 & -3.6 & 3.80 & 2.64 & \ldots & \ldots & 0.725 & 0.289 \\
LMC & Sk~$-$68~23 & 3.35 $\pm$ 0.13 & 3.58 & +6.8 & 3.75 $\pm$ 0.04 & +12.0 & +3.1 & 3.45 & 3.27 & \ldots & \ldots & 0.298 & 0.185 \\
LMC & Sk~$-$68~26 & 3.43 $\pm$ 0.24 & 3.31 & -3.4 & 3.19 $\pm$ 0.02 & -6.9 & -1.0 & 3.44 & 2.97 & \ldots & \ldots & 0.178 & 0.124 \\
LMC & Sk~$-$68~129 & 3.36 $\pm$ 0.30 & 3.21 & -4.5 & 3.08 $\pm$ 0.04 & -8.5 & -0.9 & 3.37 & 2.84 & \ldots & \ldots & 0.289 & 0.231 \\
LMC & Sk~$-$69~108 & 3.15 $\pm$ 0.16 & 3.26 & +3.4 & 3.35 $\pm$ 0.03 & +6.4 & +1.3 & 3.22 & 2.92 & \ldots & \ldots & 0.190 & 0.141 \\
LMC & Sk~$-$69~210 & 3.32 $\pm$ 0.12 & 3.32 & -0.1 & 3.32 $\pm$ 0.02 & -0.0 & -0.0 & 3.37 & 2.96 & \ldots & \ldots & 0.121 & 0.121 \\
LMC & Sk~$-$69~213 & 3.96 $\pm$ 0.36 & 3.25 & -17.9 & 2.57 $\pm$ 0.06 & -35.1 & -3.9 & 4.01 & 2.88 & \ldots & \ldots & 0.709 & 0.217 \\
LMC2 & Sk~$-$68~140 & 3.27 $\pm$ 0.24 & 2.96 & -9.4 & 3.93 $\pm$ 0.34 & +20.1 & +2.7 & 3.12 & 2.87 & \ldots & \ldots & 0.211 & 0.117 \\
LMC2 & Sk~$-$68~155 & 2.83 $\pm$ 0.23 & 2.30 & -18.8 & 5.25 $\pm$ 0.62 & +85.5 & +10.5 & 2.78 & 2.45 & \ldots & \ldots & 0.480 & 0.159 \\
LMC2 & Sk~$-$69~228 & 3.35 $\pm$ 0.33 & 3.26 & -2.7 & 3.32 $\pm$ 0.26 & -1.0 & -0.1 & 3.55 & 3.03 & \ldots & \ldots & 0.159 & 0.153 \\
LMC2 & Sk~$-$69~265 & 1.68 $\pm$ 0.19 & 1.63 & -2.7 & 2.55 $\pm$ 0.24 & +52.1 & +4.6 & 1.91 & 1.94 & \ldots & \ldots & 0.313 & 0.299 \\
LMC2 & Sk~$-$69~270 & 2.34 $\pm$ 0.22 & 1.75 & -25.1 & 6.60 $\pm$ 0.86 & +181.9 & +19.3 & 2.34 & 2.04 & \ldots & \ldots & 0.829 & 0.246 \\
LMC2 & Sk~$-$69~279 & 3.33 $\pm$ 0.26 & 3.39 & +1.7 & 3.23 $\pm$ 0.24 & -3.1 & -0.4 & 3.70 & 3.10 & \ldots & \ldots & 0.142 & 0.139 \\
LMC2 & Sk~$-$69~280 & 3.12 $\pm$ 0.27 & 3.04 & -2.7 & 3.83 $\pm$ 0.34 & +22.9 & +2.6 & 2.73 & 2.90 & \ldots & \ldots & 0.229 & 0.224 \\
LMC2 & Sk~$-$70~116 & 3.41 $\pm$ 0.27 & 3.31 & -2.8 & 2.72 $\pm$ 0.20 & -20.4 & -2.6 & 3.49 & 3.06 & \ldots & \ldots & 0.124 & 0.115 \\
\bottomrule
\end{tabular*}
\\ $^{a}$ One of the fits ($R_k$ or $R_{k,\mathrm{opt}}$) reaches an $R(V)$ bound (1 or 8).
\end{minipage}}
\end{table*}

\subsection{Limitations} \label{ssec:limitations}

The functional forms presented in this work have limitations arising from the data and the methods used to fit them. We emphasise that although we present a single-parameter prescription based on the work of \citetalias{CCM89}, we are not asserting the existence of such a relationship within the Magellanic Clouds. 
Of the three curves, only the SMC extinction has statistics reminiscent of the \citetalias{CCM89} curves, where all but 2 of its \SmcNCal\ calibrating sightlines are described by the functional form. 
However, the \SmcNCal\ sightlines used here are a subset of \SmcNSightlinesGtwofour\ sightlines from across the SMC presented in \citet{Gordon24}. 
The remaining sightlines, as discussed in Section~\ref{sec:data}, have properties that are significantly different from the average SMC extinction. Thus, even within the SMC, the single parameter form only represents a subset of the data.  

There are a few different sources of uncertainty in the data. The first is due to the fact that the extinction along the LMC and LMC2 sightlines was obtained by digitising figures from \citet{Gordon03}. We compared the digitised data to the corresponding \citetalias{FM90} fits to ensure that there are no systematic or significant deviations from the mean relationship. In addition to this, the digitised data do not have any associated errors, and all fits to these data are unweighted. As a result, the fit will be dominated by the UV data since they significantly outnumber the optical and NIR data points. This is particularly important here since the recovered $R(V)$ values obtained by fitting the functional form to the sightlines are an integral part of the method used to obtain the fit coefficients.  

The published uncertainties of the LMC and LMC2 averages could not be used (Section~\ref{sec:data}) and the uncertainties we derived from the sightline scatter include the digitisation error, so the $\chi^2$ values of the LMC and LMC2 averages are only indicative. 

The photometric $R(V)$ values of the SMC extinction and the LMC and LMC2 extinctions lie on different scales because they were derived using two different NIR curves: \citet{Decleir22} for the former and \citet{RL85} for the latter. 
Furthermore, while calibrating the fit coefficients, we assume the photometric $R(V)$ to be exact, when, in fact, they have associated uncertainties of \RvFracErrMin--\RvFracErrMax\ per cent. 
To check how much these uncertainties impact the final model, we redraw the photometric $R(V)$ of the SMC sightlines within their uncertainties \NMc\ times in a Monte Carlo procedure and use this $R(V)$ in Equation~\ref{eq:v_norm} to recalculate the extinction in $A(x)/A(V)$ for the drawn $R(V)$. To this extinction, we fit the SMC extinction curve with $R(V)$ free and find that $\Delta_R$ increases to \SmcMcDR\ per cent with the 16th--84th percentile range between \SmcMcDRLo\ per cent and \SmcMcDRHi\ per cent.

We should also note that the uncertainties quoted in Table \ref{tab:sightlines} are statistical errors. 
These are smaller than the photometric uncertainties and do not account for systematic errors. Systematic deviations are best identified through residuals, as seen in the case of SMC~5-398 discussed in Section~\ref{ssec:prediction}.

The sightline-to-sightline scatter in each family of curves grows steadily with decreasing wavelength, which limits the usefulness of the model at short wavelengths. 
Half the 16th--84th percentile range of the residuals (Figure~\ref{fig:residual}) at $x=4 \, \mu \mathrm{m}^{-1}$ is \SmcScatFour, \LmcScatFour\ and \LmctwoScatFourTwosf\ for the SMC, LMC and LMC2, respectively, and increases to \SmcScatEight, \LmcScatEight\ and \LmctwoScatEight\ at $x=8 \, \mu \mathrm{m}^{-1}$.

These functional forms are practical prescriptions provided with the intent of identifying whether extinction along other sightlines has characteristics similar to the SMC, LMC or LMC2. With these caveats in mind, the next section discusses the possible practical applications for these curves.

%---------------------------------------------------------
\section{Using the Extinction Curves} \label{sec:usage}

The functional forms that we have provided in this work are intended to be used in studies involving extinction. For this purpose, Python implementations of these curves are available on GitHub. Aside from the functional forms, the repository also provides the data and code that reproduce the results in the paper. 

We foresee two major use cases for the curves: one where the extinction type and the $R(V)$ value are known, and the user requires the extinction across a range of wavelengths. The other case is the inverse, where only the extinction data is available, and the requirement is to identify the functional form which works best for the data and its best-fit $R(V)$. In the following subsections, we will address each of these cases separately, provide example code and discuss particulars that need to be considered when using the functional forms. 

\subsection{Forward case}

This is the simplest use case, where, for a given $R(V)$ and extinction type, the functional forms can be used to calculate extinction across a grid of $x$ values for dereddening stellar spectra or SED modelling. This can be done by implementing the \citetalias{CCM89} functional form with the UV coefficients substituted with the values given in Table~\ref{tab:pars} or by using the implementation provided on GitHub. The GitHub code takes $x$ in units of inverse microns and $R(V)$ as inputs, the former as an int, float or a NumPy array and returns the corresponding extinction values. Sample code for this use case is provided below.  

\begin{verbatim}
import numpy as np
from LMC2 import LMC2Extinction

# x in inverse microns:
x = 1.0 / np.array([0.15, 0.22, 0.44, 0.55, 2.2])   

# A(lambda)/A(V) at R(V) = 2.76:
alav = LMC2Extinction.axav(x, 2.76)                 

\end{verbatim}

% Generated by revision/t8_tables.py from numbers.json -- do not edit.
\begin{table*}
\caption{Each curve fitted to the extinction of AzV~456 in $k(x)$, weighted by the \protect\citet{Gordon24} uncertainties.
(a) $R(V)$ known: reduced $\chi^2$ of the UV ($3.3 < x \le 8\,\mu\mathrm{m}^{-1}$, 732 points) at the photometric $R(V) = 2.39 \pm 0.10$ of \protect\citet{Gordon24}, with no free parameter. (b) $R(V)$ unknown: best-fit $R(V)$ from the UV, its statistical error
$\sigma$, the error scaled by $\sqrt{\chi^2_\nu}$, and the reduced $\chi^2_\nu$ ($N - 1$ degrees of
freedom). (c) As (b) for the full curve, $x \le 8\,\mu\mathrm{m}^{-1}$ (the \protect\citet{Gordon24} $JHK$ and $UBV$ points
and the UV; 738 points). Rows are in order of $\chi^2_\nu$ in (b). No fit reaches an $R(V)$ bound (1 or 8). The photometric $R(V) = 2.39$ lies outside the calibrated range of the LMC curve (3.15--3.96), so the LMC entry in column (a) is an extrapolation.}
\label{tab:example_fit}
\centering
\begin{tabular}{lrrrrrrrrr}
\toprule
& (a) $R(V)$ known & \multicolumn{4}{c}{(b) $R(V)$ unknown, UV} & \multicolumn{4}{c}{(c) $R(V)$ unknown, full curve} \\
\cmidrule(lr){2-2}\cmidrule(lr){3-6}\cmidrule(lr){7-10}
Curve & $\chi^2_\nu$ & $R(V)$ & $\sigma$ & $\sigma\sqrt{\chi^2_\nu}$ & $\chi^2_\nu$ & $R(V)$ & $\sigma$ & $\sigma\sqrt{\chi^2_\nu}$ & $\chi^2_\nu$ \\
\midrule
LMC2 (this work) & 8.3 & 2.871 & 0.024 & 0.067 & 7.8 & 2.833 & 0.023 & 0.064 & 7.9 \\
LMC (this work) & 118.1 & 3.435 & 0.004 & 0.012 & 10.6 & 3.432 & 0.004 & 0.012 & 10.9 \\
Milky Way (CCM) & 19.7 & 2.598 & 0.007 & 0.028 & 18.3 & 2.598 & 0.007 & 0.028 & 18.3 \\
SMC (this work) & 124.4 & 5.480 & 0.014 & 0.103 & 56.0 & 5.378 & 0.014 & 0.103 & 57.9 \\
\bottomrule
\end{tabular}
\end{table*}

\subsection{Inverse case} \label{ssec:inverse}
For the observed data, our curves can also be used to identify the extinction curve which provides the best fit. We illustrate this using the example of the SMC sightline AzV~456 from the SMC Wing. This sightline belongs to the category of sightlines tagged as having a significant bump in \citet{Gordon24} and has not been used in the development of any of the extinction curves provided, and thus is an ideal test case for our models. 

To the extinction data, we fit the three Magellanic Cloud extinctions as well as the \citetalias{CCM89} Milky Way extinction. 
The results are given in Table~\ref{tab:example_fit}. 
We interpret the results using two criteria: the goodness of fit of the functional form to the extinction at its photometric $R(V)$ and $R(V)$ recovery when the functional form is fitted to the extinction in $k(x)$.

At its photometric $R(V)$ (\AzvRvGtwofour~$\pm$~\AzvRvGtwofourErr; \citealp{Gordon24}), extinction towards AzV~456 is best described by the LMC2 curve, with a reduced $\chi^2$ of \AzvLmctwoChiFixed, followed by the Milky Way curve  with a reduced $\chi^2$ of \AzvCcmChiFixed. 
When fitted to only the UV section, the LMC2 curve returns an $R(V)$ of \AzvLmctwoRvKuv~$\pm$~\AzvLmctwoRvKuvErrSc, which differs from the photometric $R(V)$ value by \AzvLmctwoDevKuvPct\ per cent, with a reduced $\chi^2$ of \AzvLmctwoChiKuv.
This offset is comparable to the $\Delta_R$ of UV fits in $k(x)$ for the LMC2 calibrating sightlines (\LmctwoDRK\ per cent; Table~\ref{tab:null}). The family identification is informative, but the inferred $R(V)$ is not a substitute for a photometric one.
Fitting the full curve gives nearly the same values. None of the curves fits within the uncertainties, so the best-fitting family is the closest of the four rather than an exact description of this sightline.

\begin{figure}
    \centering
    \includegraphics[width=\columnwidth]{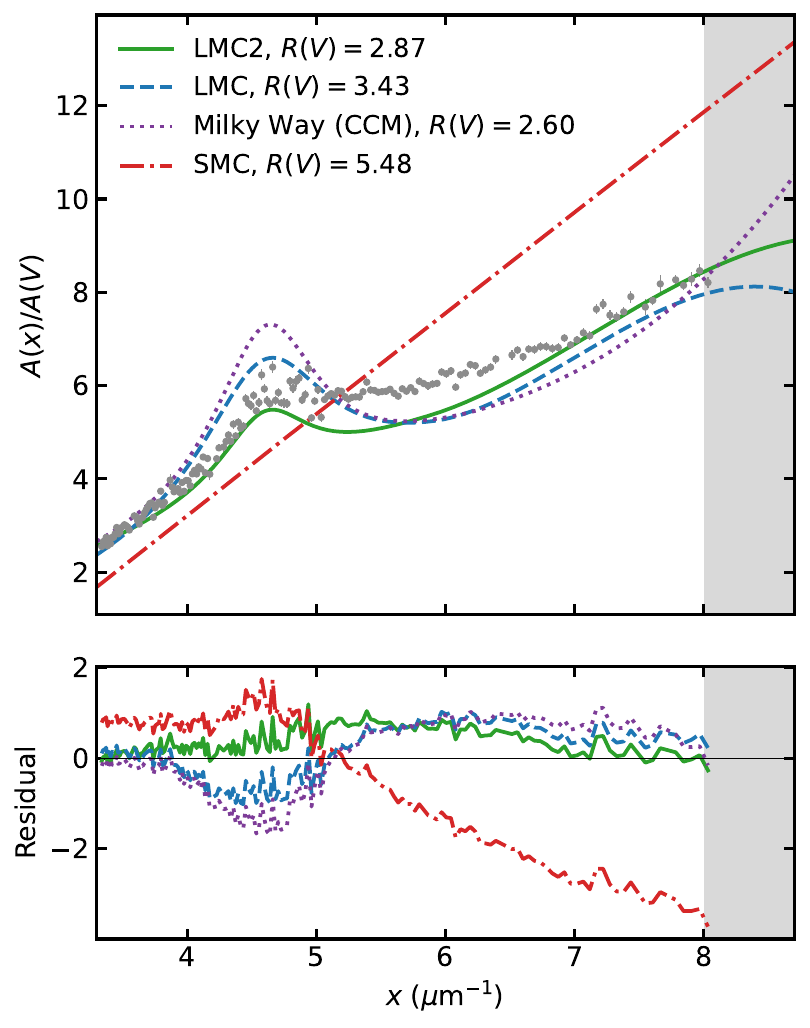} \par\nointerlineskip
    \caption{Upper panel: the UV extinction, $A(x)/A(V)$, of AzV~456 (grey circles) binned to a resolution of 10\,\AA\ for display; the fits use the unbinned data, with the SMC (red dash-dot line), LMC (blue dashed line), LMC2 (green solid line) and Milky Way (purple dotted line) curves each at the $R(V)$ that best fits the UV (Table~\ref{tab:example_fit}, case b). The LMC2 curve fits best at $R(V) =$~\AzvLmctwoRvKuv, which differs from the photometric \AzvRvGtwofour\ by \AzvLmctwoDevKuvPct\ per cent. Lower panel: residuals, data minus curve, in the same units. The LMC2 model has the lowest residuals, but the curve is not an exact description of the extinction as it deviates from the data between the bump and the far-UV rise. The shaded region, $x >$~\XMax~$\mu \mathrm{m}^{-1}$, is beyond the calibrated range. }
    \label{fig:example1}
\end{figure}

The fits are also shown in Figure~\ref{fig:example1}: the upper panel shows the extinction of the sightline with the best-fitting curves, and the lower panel the residuals in the same units. The LMC2 residuals are the smallest, but they are not random: they swing across the bump and stay positive between the bump and the far-UV rise, which points to a difference in the width and centre of the bump between AzV~456 and the LMC2 curve. 
Since these functional forms, like the \citetalias{CCM89} curves they were based on, represent the average behaviour of the extinction curve at a given $R(V)$, deviations from the mean curve are to be expected. The code used to implement this fit is available in the GitHub repository. 

\subsection{Practical cautions} \label{ssec:caution}

\subsubsection{Validity ranges}
Each extinction curve has a range of $R(V)$ within which it can be considered valid based on the sightlines used to develop the curve: 2.0--5.6 for the SMC, 3.15--3.96 for the LMC and 1.68--3.41 for the LMC2. 
Limiting the validity range of the extinction curve by $R(V)$ is important because $R(V)$ is commonly taken as an indicator of average grain size \citep{Weingartner01}; in the limit of very large grains the extinction becomes grey, so $A(x)/A(V)$ should tend to 1 at all wavelengths as $R(V) \to \infty$.
But from Figure \ref{fig:ccm_lmc_smc}, we can see that extrapolating the linear relationship to large $R(V)$ values leads to $A(UV)/A(V) < 1$, which is unphysical. 

Moreover, the coefficients of all three extinction curves are calibrated based on the sightlines which lie within the specified $R(V)$ range. 
Outside of their respective ranges, the behaviour of the extinction curve is unknown and consequently, the best-fit $R(V)$ obtained would be unreliable. 
 
The use of the extinction curve should also be limited to the wavelength range $0.4545\, \mu \mathrm{m}^{-1} \leq x \leq 8 \, \mu \mathrm{m}^{-1}$ (0.125--2.2\,$\mu$m) because the UV segment was fitted only to $x \leq 8\,\mu\mathrm{m}^{-1}$ (Section~\ref{sec:CCM}), and the optical and NIR segments were checked against the average curves only up to the $K$ band. 
Thus, beyond this limit, the curves are extrapolations and should be used with caution.  

\subsubsection{Uncertainties}
In the forward case, the resulting extinction curves have an associated uncertainty arising from the scatter of the individual sightlines around the mean curve at their respective $R(V)$ values. The SMC extinction curve, for example, has an uncertainty of \SmcScatFour\ at $x = 4 \, \mu \mathrm{m}^{-1}$, which increases to \SmcScatEight\ at $x = 8 \, \mu \mathrm{m}^{-1}$ (see Section~\ref{ssec:limitations} and Figure~\ref{fig:residual}). 
  
In the inverse case, the best-fitting $R(V)$ carries a calibration uncertainty in addition to its statistical error. 
The leave-one-out $\Delta_R$ of Section~\ref{ssec:loo} (\SmcLooDR, \LmcLooDR\ and \LmctwoLooDR\ per cent) applies to fits in $A(x)/A(V)$; it measures the internal consistency of the calibration, but forming $A(x)/A(V)$ already requires $R(V)$. 
A user seeking $R(V)$ must instead fit the reddening curve $k(x)$. There, the UV alone recovers the photometric $R(V)$ of the calibrating sightlines only to \SmcLooDRK, \LmcLooDRK\ and \LmctwoLooDRK\ per cent (leave-one-out; Table~\ref{tab:null}), and the \AzvLmctwoDevKuvPct\ per cent offset found for AzV~456 (Section~\ref{ssec:inverse}) is typical. 
An $R(V)$ inferred from UV data alone should therefore be treated as indicative. Where optical and NIR photometry are available, including them improves the recovery in the LMC and LMC2 (\LmcDRKOptnir\ and \LmctwoDRKOptnir\ per cent; Section~\ref{ssec:rv_source}). 

The curves are also less well determined away from the middle of each calibrated range. Over \NBoot\ bootstrap recalibrations, the maximum 16th--84th percentile half-width of the SMC curve over $3.3 < x \leq 8 \, \mu \mathrm{m}^{-1}$ reaches \SmcEnvLoPct\ per cent at $R(V)=2$ and \SmcEnvHiPct\ per cent at $R(V)=5.6$, the lower and upper ends of its range. The corresponding values are \LmcEnvLoPct\ per cent and \LmcEnvHiPct\ per cent in the LMC and \LmctwoEnvLoPct\ per cent and \LmctwoEnvHiPct\ per cent in the LMC2.

\section{Summary} \label{sec:summary}
Until now, Magellanic-type extinction curves covering the far-UV to the NIR were available only as fixed templates, which can be adopted for a sightline but not fitted to it. 
In this paper, we have constructed analytic, $R(V)$-dependent forms of the SMC, LMC and LMC2 extinction curves that are continuous from the far-UV to the NIR. 
The analytical prescriptions are defined by Equation~\ref{eq:ccm}, with the UV parts of $a(x)$ and $b(x)$ given by Equations~\ref{eq:ccm_a} and \ref{eq:ccm_fa}, and \ref{eq:ccm_b} and \ref{eq:ccm_fb}, and their coefficients listed in Table~\ref{tab:pars}.
We keep the optical and NIR regions of \citetalias{CCM89} unchanged, after verifying that they are consistent with the optical and NIR data of all three average curves. We keep the algebraic form of the \citetalias{CCM89} UV segment but refit its coefficients separately for each family, imposing continuity at $x = 3.3\,\mu\mathrm{m}^{-1}$. 
We regard the resulting prescriptions as reliable between 0.125 $\mu \mathrm{m}$ ($x = 8\,\mu\mathrm{m}^{-1}$) and the K band ($2.2\,\mu\mathrm{m}$) for all three families of curves. For the SMC, however, the NIR section is tested against the average curve only because the quality cut removes most of the $J$, $H$ and $K$~band photometry.    
Our main findings are as follows.

\begin{enumerate}
    \item Each prescription reproduces the published average curve from which it was constructed. When fitted with $R(V)$ free, the SMC curve gives $R(V) =$~\SmcRvAvgTwodp, which is within \SmcRvAvgDev\ per cent of its nominal value. For the LMC and LMC2 curves, the best-fit $R(V)$ values are \LmcRvAvgTwodp\ and \LmctwoRvAvgTwodp, which are within \LmcRvAvgDev\ per cent and \LmctwoRvAvgDevTwosf\ per cent of their nominal values.   

    \item When evaluated at the photometric $R(V)$ of each of the \SmcNCal\ sightlines with no free parameters, the SMC prescription reproduces their UV extinction ($x > 3.3\,\mu\mathrm{m}^{-1}$) with a median reduced $\chi^2$ of \SmcMedChiRphot, with \SmcNChiLtTwo\ of the \SmcNCal\ below 2. The Milky Way relation of \citetalias{CCM89} gives a median reduced $\chi^2$ of \SmcCcmStat\ on the same data. 

    \item The shapes of all three curves are set by the published averages, and their $R(V)$ dependence is calibrated so that fits to the individual sightlines return their photometric $R(V)$. Using leave-one-out analysis, the out-of-sample median $\Delta_R$ was found to be higher than the in-sample value for all three curves: \SmcLooDR, \LmcLooDR\ and \LmctwoLooDR\ per cent, indicating that $R(V)$ recovery is sample-dependent.  

    \item The agreement in (iii) is a property of the calibration. Recalibrating with the photometric $R(V)$ randomly permuted gives similar deviations ($p =$ \SmcPermPTwosf, \LmcPermPTwosf\ and \LmctwoPermPTwosf), and, when fitted to the UV reddening $k(x)$, the curves recover $R(V)$ no better than a null model (\SmcDRK\ per cent, \LmcDRK\ per cent and \LmctwoDRK\ per cent, against \SmcNullDRK\ per cent, \LmcNullDRK\ per cent and \LmctwoNullDRK\ per cent). In that space the $R(V)$ information lies in the optical and NIR, where $R(V)$ is measured: the optical-NIR fits do better in the LMC and LMC2 (\LmcDRKOptnir\ and \LmctwoDRKOptnir\ per cent), but not in the SMC, whose NIR photometry is mostly removed by the quality cut (\SmcDRKOptnir\ per cent).

    \item The prescriptions have identifiable limits. Two well-measured SMC sightlines, AzV~214 and SMC~5-398, are not described by the SMC functional form. The scatter of individual sightlines about the prescriptions grows by factors of \SmcScatGrowth, \LmcScatGrowth\ and \LmctwoScatGrowth\ (SMC, LMC, LMC2) between $x = 4$ and $8\,\mu\mathrm{m}^{-1}$, and the high-$R(V)$ end of the SMC calibration rests on \SmcNRvGtFourpteight\ sightlines with $R(V) > 4.8$. Finally, the photometric $R(V)$ values against which the curves are calibrated rest on different NIR extinction curves for the SMC \citep{Decleir22} and for the LMC and LMC2 \citep{RL85}, so the two $R(V)$ scales need not be identical.

    \item The calibration provided here is limited by the available samples: more UV extinction curves along sightlines with a wider range of $R(V)$, particularly in the LMC, are needed to constrain the $R(V)$ dependence independently.
\end{enumerate}

Over the range of $R(V)$ sampled within each family, a single-parameter description reproduces the sightlines at their photometric $R(V)$. 
The practical value of this work is that a Magellanic-type extinction curve can now be fitted to an individual sightline, or evaluated at a chosen $R(V)$, in the same way as the \citetalias{CCM89} relation is used for Milky Way dust. 
Section~\ref{sec:usage} explains how to choose between the three families and over which ranges they can be trusted, with a worked example. 
We hope the prescriptions will be useful for resolved extinction studies in the Local Group, for absorbers towards gamma-ray bursts and quasars, and as a Magellanic-type option in SED-fitting and radiative-transfer codes.

\section*{Acknowledgements}

We thank Karl Gordon for making the extinction curves of \citet{Gordon24} public. This work uses \texttt{numpy} \citep{Harris20}, \texttt{scipy} \citep{Virtanen20}, \texttt{astropy} \citep{Astropy13, Astropy18, Astropy22}, \texttt{matplotlib} \citep{Hunter07} and \texttt{dust\_extinction} \citep{Gordon24JOSS}. AI tools were used to help test the codes used in this study and to structure the text of this manuscript. We independently verified all AI assisted material and take full responsibility for the content.  

%%%%%%%%%%%%%%%%%%%%%%%%%%%%%%%%%%%%%%%%%%%%%%%%%%
\section*{Data Availability}

The SMC extinction curves of \citet{Gordon24} are available at \url{https://zenodo.org/records/11187458}. The prescriptions are available as Python code at \url{https://github.com/sandhyasanil/xMC_Extinction} (DOI: 10.5281/zenodo.24650228), and the release that reproduces every number, figure and table in this paper is archived at Zenodo, DOI: 10.5281/zenodo.24650240. 



\bibliographystyle{mnras}
\bibliography{example} % if your bibtex file is called example.bib

%\begin{thebibliography}{99}
%\end{thebibliography}

%%%%%%%%%%%%%%%%%%%%%%%%%%%%%%%%%%%%%%%%%%%%%%%%%%

%%%%%%%%%%%%%%%%% APPENDICES %%%%%%%%%%%%%%%%%%%%%

\appendix

\section{Robustness of the Calibration} \label{app:A}

\textbf{Seeds:} The coefficients that we have adopted are one set of a family of almost degenerate solutions. 
Across the \NSeeds\ seeds that we used, we obtained different coefficients which give $\Delta_R$ between \SmcDRSeedLo--\SmcDRSeedHi\ per cent in the SMC, \LmcDRSeedLo--\LmcDRSeedHi\ per cent in the LMC and \LmctwoDRSeedLo--\LmctwoDRSeedHi\ per cent in the LMC2.
The resulting curves differ by up to \SmcCurveSeedPct\ per cent in the SMC, \LmcCurveSeedPct\ per cent in the LMC and \LmctwoCurveSeedPct\ per cent in the LMC2.
Since these seeds are used as inputs to a random number generator called by \texttt{scipy.optimize.differential\_evolution}, the exact values of the coefficients obtained depend on both the seed and the software versions, but since the coefficient sets are nearly equivalent, the resulting curves differ only at the level given above. 

\textbf{Bounds:} Table~\ref{tab:bounds} gives the coefficient bounds used for fitting. Only the LMC $b_3$ coefficient hits a bound. 
% Generated by revision/t8_tables.py from config.yaml -- do not edit.
\begin{table*}
\caption{Bounds on the free coefficients (the same box for every family; $f_{a2}$, $f_{b2}$ of the SMC are set to 0). SMC order: $a_2, a_3, b_2, b_3, f_{a1}, f_{b1}, \gamma$; LMC and LMC2: $a_2, a_3, b_2, b_3,
f_1, f_2, \gamma$.}
\label{tab:bounds}
\centering
\begin{tabular}{llllllllll}
\toprule
SMC & [-1, 1] & [-2, 2] & [0, 5] & [-2, 4] & [-0.5, 0.5] & [-0.5, 0.5] & [0.005, 2] \\
LMC, LMC2 & [-1, 1] & [-2, 2] & [0, 5] & [-2, 4] & [-0.5, 0.5] & [-0.5, 0.5] & [0.005, 2] \\
\bottomrule
\end{tabular}
\end{table*}

\textbf{Bootstrap:} The 16th--84th percentile ranges of the coefficients given in Table~\ref{tab:pars} were calculated using the bootstrap method: we resample the calibrating sightlines for each family with replacement \NBoot\ times and rederive the coefficients for each sample. 
In \LmcBootNNc\ LMC and \LmctwoBootNNc\ LMC2 resamples, the sightlines were repeated so often that the minimised $\Delta_R$ reached zero and the optimiser did not meet its convergence criterion within \DeMaxiter\ generations. These values are also included.

\textbf{Variants:} Extending the fit range to $x \leq 8.7 \, \mu \mathrm{m}^{-1}$ gives $\Delta_R$ of \SmcXeightsevenDR\ per cent in the SMC, \LmcXeightsevenDR\ per cent in the LMC and \LmctwoXeightsevenDR\ per cent in the LMC2. 
Fitting the LMC average curve weighted and unweighted gives the same $\Delta_R$ of \LmcGZeroThreeerrDR\ per cent.
Similarly, weighted and unweighted fits of the LMC2 average curve give the same $\Delta_R$ of \LmctwoGZeroThreeerrDR\ per cent.
.  

\textbf{Zero-information test:} To see what the calibration returns when the curve shapes carry no $R(V)$ information, we built \InjNSets\ synthetic SMC sets in which each sightline's reddening curve is the mean curve, scaled by a random amplitude with the spread of the real sightlines and noise drawn from its uncertainties. The photometric $R(V)$ values are assigned at random, and each set is calibrated with the same procedure. They give a median $\Delta_R$ of \InjDRMed\ per cent (16th--84th percentiles \InjDRLo--\InjDRHi) in $A(x)/A(V)$ and \InjDRKMed\ per cent (\InjDRKLo--\InjDRKHi) in $k(x)$; \InjNLeReal\ of the \InjNSets\ sets reach the \SmcDR\ per cent of the real SMC sample or lower.

\section{Tests for source of $R(V)$ information} \label{app:B}

\subsection{Fits to the reddening curve $k(x)$}
%% Why is it called k-space?
%% SS: Corrected
The $V$-band normalised extinction $A(x)/A(V)$ was derived by using the photometric $R(V)$ of each sightline in Equation~\ref{eq:v_norm}, which can introduce a correlation between $A(x)/A(V)$ and $R(V)$. 
So if the UV extinction itself bears any $R(V)$ information outside of this, the $R(V)$ recovery when fitting the extinction in $k(x)$ should be comparable to $R(V)$ recovery when fitting to $A(x)/A(V)$. 

\begin{figure*}
    \centering
    \includegraphics[width=\textwidth]{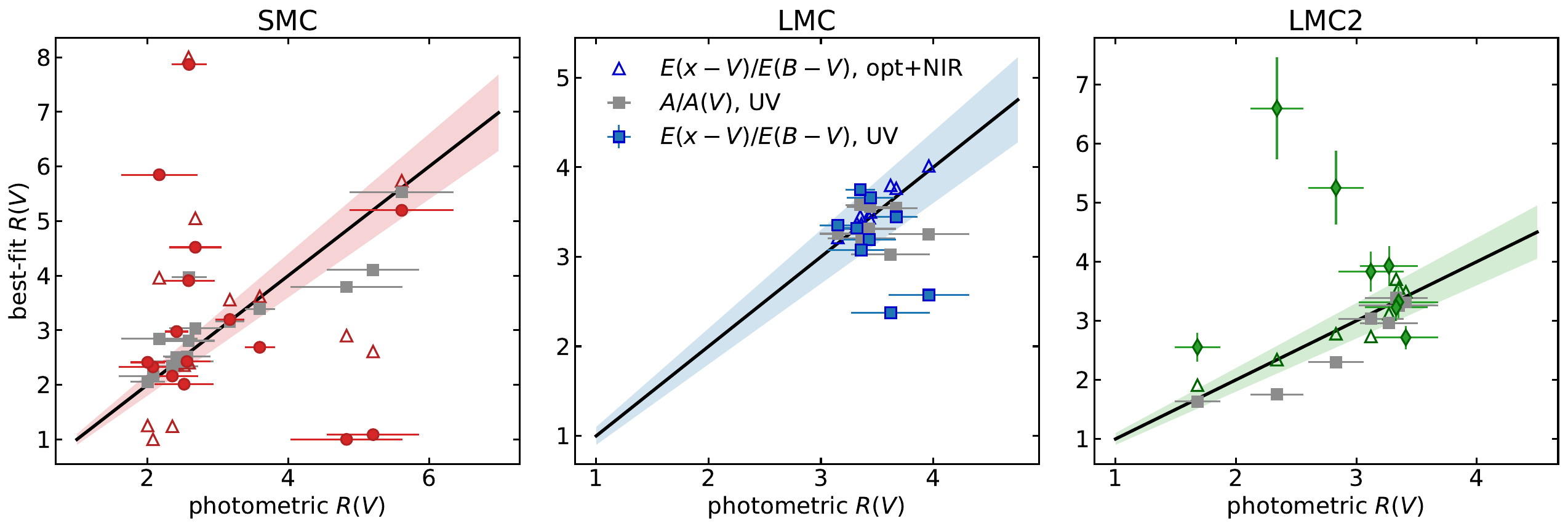} \par\nointerlineskip
    \caption{Best-fitting $R(V)$ against photometric $R(V)$ for the calibrating sightlines of the SMC, LMC and LMC2 (MR~12~Star~9, which is not used in the calibration, is not shown). Filled symbols (red circles for the SMC, blue squares for the LMC and green diamonds for the LMC2): fits to the UV ($3.3 < x \leq \XMax\,\mu\mathrm{m}^{-1}$) of $k(x)$, with their statistical errors; open triangles: fits to its optical and NIR part (for the SMC mostly $U$, $B$ and $V$: $J$ band extinction crosses the quality cut in \SmcNKeepJ\ sightlines and $H$ in \SmcNKeepH); small grey squares: fits to the UV of $A(x)/A(V)$, the space in which the curves are calibrated. Horizontal error bars: photometric uncertainties. The line is equality and the coloured band represents $\pm 10$ per cent deviation. Some SMC fits reach the $R(V)$ fit bounds of \RvLo\ and \RvHi. The $R(V)$ values recovered from fits to $A(x)/A(V)$ are tightly clustered around the line of equality. In contrast, the $R(V)$ recovered from fits to $k(x)$ is more scattered, indicating that the $R(V)$ information recovered from fits to $A(x)/A(V)$ is at least in part due to the use of photometric $R(V)$ in Equation~\ref{eq:v_norm}.}
    \label{fig:rv_v_rv}
\end{figure*}

In this test, we fit the UV part and the optical-NIR parts of the extinction curves separately to the data in $k(x)$. This is because $R(V)$, being related to the $V$-band and $B$-band extinctions and derived using NIR photometry, is intrinsically related to the optical-NIR parts of the extinction curve. The UV segment, by contrast, has no such relation to $R(V)$.
Thus if the UV extinction recovers $R(V)$ better than the optical-NIR extinctions in $k(x)$ space, it could indicate the UV extinction bears some amount of $R(V)$ information. 
The results of this test are shown graphically in Figure~\ref{fig:rv_v_rv}.

Fitting the optical-NIR part alone gives $\Delta_R$ of \SmcDRKOptnir\ per cent for the SMC, \LmcDRKOptnir\ per cent for the LMC and \LmctwoDRKOptnir\ per cent for the LMC2, against \SmcDRK\ per cent, \LmcDRK\ per cent and \LmctwoDRK\ per cent when fitting the UV segment alone. 
In the LMC and LMC2, the optical-NIR fit also recovers $R(V)$ within 10 per cent of the photometric value for more sightlines than the UV fit: \LmcNWithinTenKopt\ of \LmcNCal\ sightlines with the optical-NIR fit against \LmcNWithinTenKuv\ with only the UV fit for the LMC, and \LmctwoNWithinTenKopt\ of \LmctwoNCal\ sightlines with the optical-NIR fit against \LmctwoNWithinTenKuv\ using just the UV fit for the LMC2. 
In the SMC, the UV fit gives the lower $\Delta_R$, but the optical-NIR fit is within 10 per cent for more sightlines (\SmcNWithinTenKopt\ of \SmcNCal\ sightlines using the optical-NIR segment, against \SmcNWithinTenKuv\ sightlines with the UV segment). 
The SMC optical-NIR fits rest almost entirely on the $U$, $B$ and $V$ bands: the quality cut of Section~\ref{sec:data} keeps $J$ in \SmcNKeepJ\ sightlines, $H$ in \SmcNKeepH\ and $K$ in \SmcNKeepK. 

For the LMC and LMC2, the optical-NIR fits recover $R(V)$ with a lower deviation and in more sightlines than the UV fits, so in these families the UV extinction carries less $R(V)$ information than the optical and NIR. 
In the SMC, although the UV fit gives the lower $\Delta_R$, the optical-NIR fit recovers $R(V)$ within 10 per cent for more sightlines despite being derived almost entirely without NIR points. Thus neither result shows $R(V)$ information in the UV beyond that in the optical.

\subsection{Null-model tests}

We develop a null model for each sightline by taking the unweighted mean of $k(x)$ of all the other sightlines, $\bar{k}(x)$. 
To this curve, we fit our extinction curves in the form of $k(x)$ and compare the recovered $R(V)$ to the median of the photometric $R(V)$ values of the sightlines used to derive $\bar{k}(x)$. 
This gives us a $\Delta_R$ of \SmcNullDRK\ per cent for the SMC, \LmcNullDRK\ per cent for the LMC and \LmctwoNullDRK\ per cent for the LMC2, so the null model does at least as well as the UV fits of our curves in this space in all three families (\SmcDRK\ per cent for the SMC, \LmcDRK\ per cent for the LMC and \LmctwoDRK\ per cent for the LMC2).

We then convert this $\bar{k}$ to $A(x)/A(V)$ with the photometric $R(V)$ of each sightline and fit our functional form to it. 
This tells us how much of the $R(V)$ recovery is because of Equation~\ref{eq:v_norm} and the calibration itself: if the extinction carries $R(V)$ information outside of Equation~\ref{eq:v_norm}, the $R(V)$ recovery of the null model for each sightline should be significantly worse than the $R(V)$ recovery when fit to the sightline extinction itself. 
Fitting our functional forms to the null models gives $\Delta_R$ of \SmcNullDR\ per cent for the SMC, \LmcNullDR\ per cent for the LMC and \LmctwoNullDR\ per cent for the LMC2 which are higher than the $\Delta_R$ values obtained by fitting the functional forms to the sightline extinctions. However, the best-fit $R(V)$ returned for each sightline, $R_\text{null}$, is related to the photometric $R(V)$ used to convert each sightline into $A(x)/A(V)$ scaled by the ratio of $\bar{k}$ to the sightline's UV reddening, indicating that any degradation in $R(V)$ recovery of the null model is due to spread in the UV extinction rather than any $R(V)$ information in the extinction itself.  

\subsection{Permutation tests}

In this method, we first recalculate $A(x)/A(V)$ for each sightline \NPerm\ times with the photometric $R(V)$ randomly permuted among sightlines of each family. 
For each permutation, we rederive the functional forms and compute $\Delta_R$ (Equation~\ref{eq:dR}) for the recalibrated forms. 
If the UV extinction itself carries any $R(V)$ information, almost every permuted calibration should have $\Delta_R$ higher than our functional form, which is designed to recover $R(V)$ best for each sightline at its true $R(V)$.  
The median $\Delta_R$ of these recalibrations is \SmcPermDR\ per cent against \SmcDR\ per cent using our functional form for the SMC, \LmcPermDR\ per cent against \LmcDR\ per cent for the LMC and \LmctwoPermDR\ per cent against \LmctwoDR\ per cent for the LMC2. 
The $p$~value of the permutations is $p =$~\SmcPermPTwosf\ for the SMC, \LmcPermPTwosf\ for the LMC and \LmctwoPermPTwosf\ for the LMC2, indicating that the $R(V)$ recovery by our functional form is not significantly better than those obtained by the recalibrated fits to the permuted sightlines.
 
%---------------------------------------------------------
\section{Functional Forms Fit to Sightlines} \label{app:C}

\begin{figure*}
    \centering
    \includegraphics[width=\textwidth]{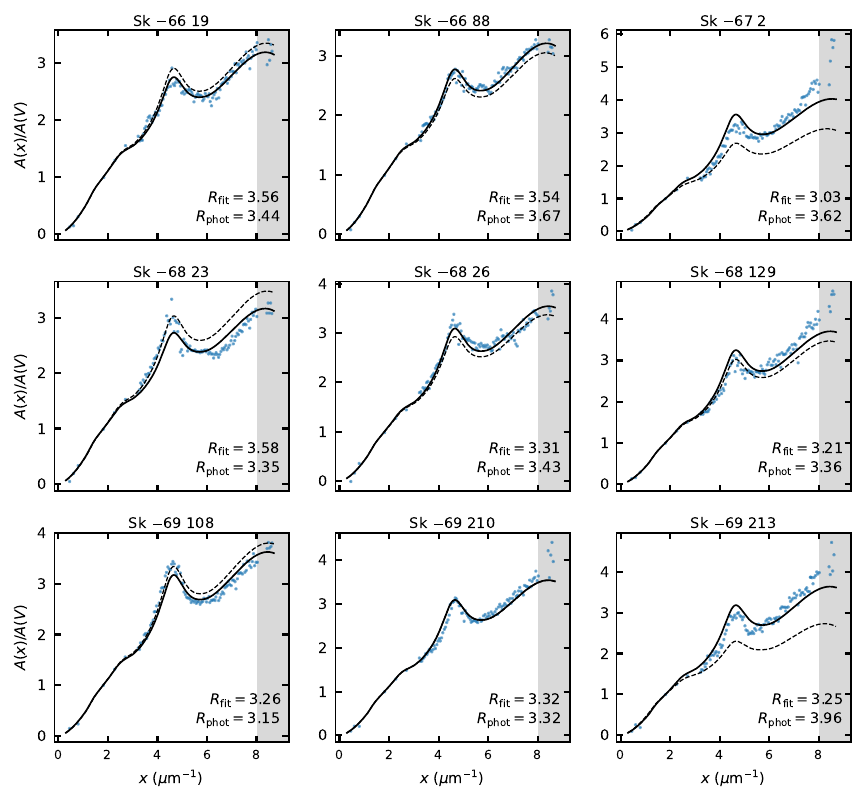} \par\nointerlineskip
    \caption{The \LmcNCal\ LMC calibrating sightlines (points) with the LMC curve at their best-fitting (solid) and photometric (dashed) $R(V)$. The sightlines differ considerably in bump amplitude, width and far-UV rise.}
    \label{fig:lmc_slines}
\end{figure*}

\begin{figure*}
    \centering
    \includegraphics[width=\textwidth]{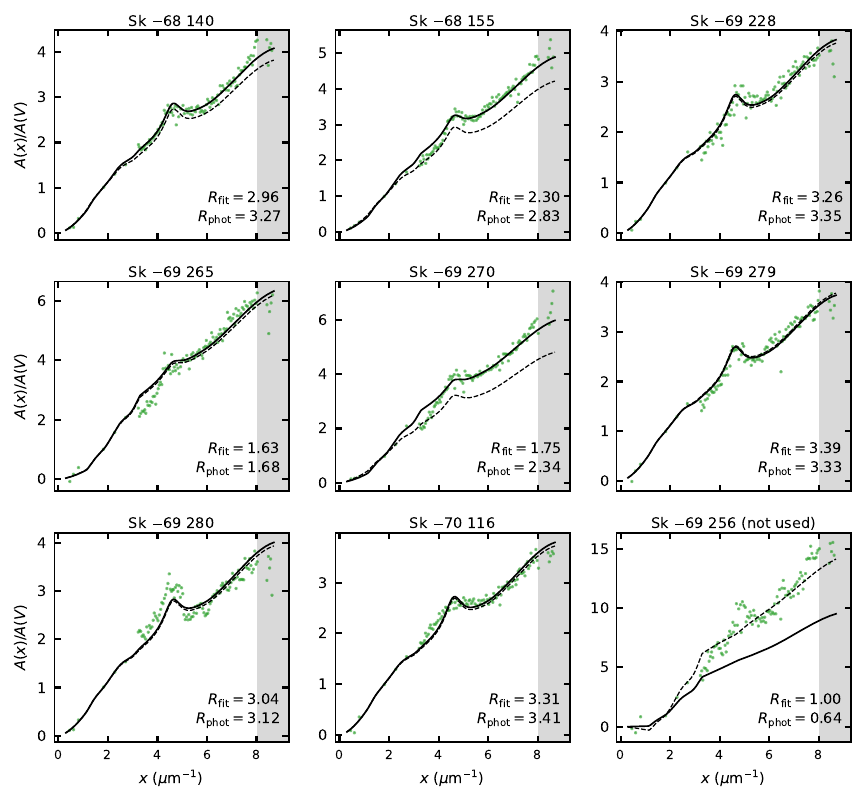} \par\nointerlineskip
    \caption{The \LmctwoNCal\ LMC2 calibrating sightlines (points) with the LMC2 curve at their best-fitting (solid) and photometric (dashed) $R(V)$. Sk~$-$69~256 is included for reference purposes only; it has not been used in the analysis because of its unphysically low $R(V)$ of 0.64 \protect\citep{Gordon03}.}
    \label{fig:lmc2_slines}
\end{figure*}

\begin{figure*}
    \centering
    \includegraphics[scale = 1]{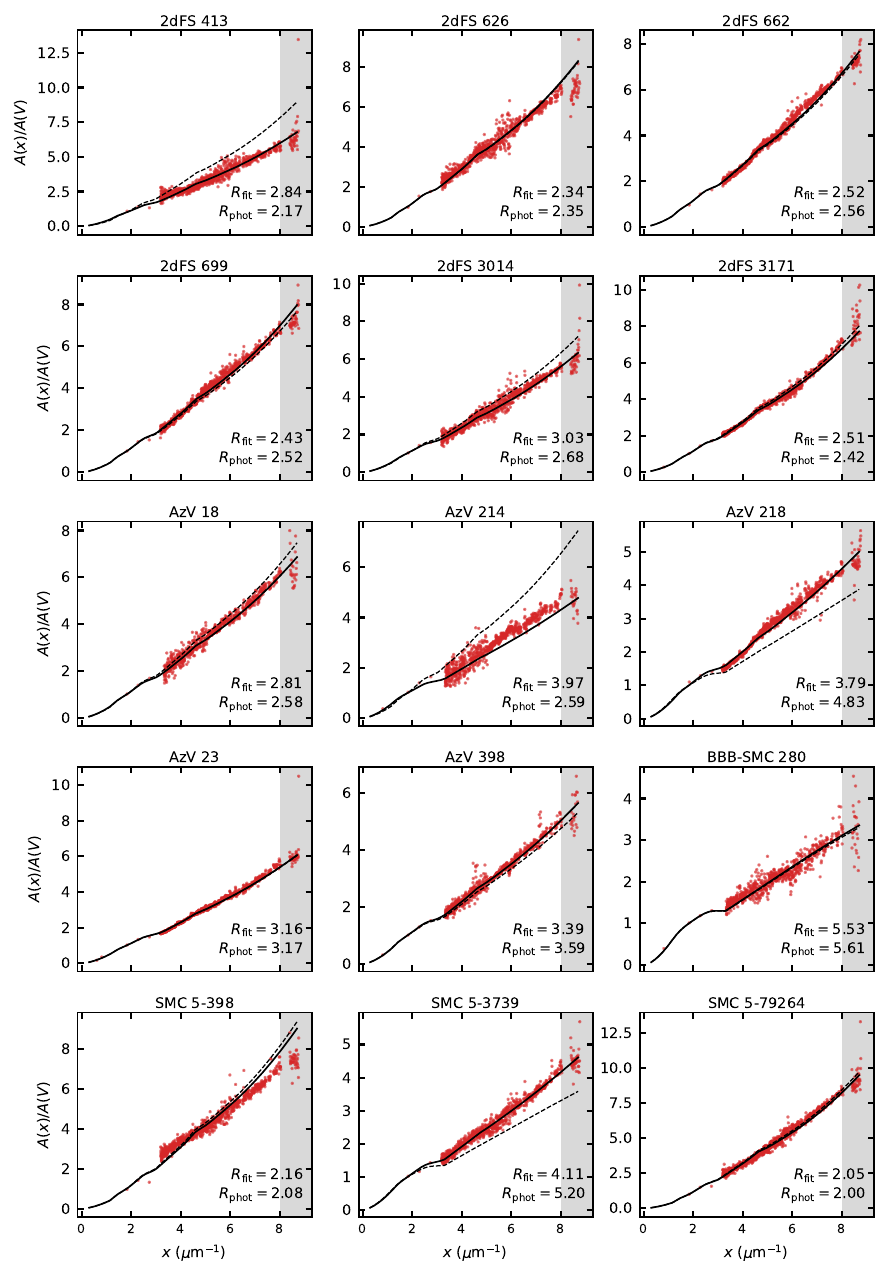} \par\nointerlineskip
    \caption{The \SmcNCal\ SMC calibrating sightlines (points) with the SMC curve at the best-fitting (solid) and photometric (dashed) $R(V)$ (MR~12~Star~9 is not used; Section~\ref{sec:data}). AzV~214 and SMC~5-398 are not described by the SMC curve.}
    \label{fig:smc_slines}
\end{figure*}

Figures~\ref{fig:lmc_slines}--\ref{fig:smc_slines} show each calibrating sightline with its family curve at the photometric and best-fitting $R(V)$.

%%%%%%%%%%%%%%%%%%%%%%%%%%%%%%%%%%%%%%%%%%%%%%%%%%

% Don't change these lines
\clearpage
\bsp	% typesetting comment
\label{lastpage}
\end{document}